\documentclass{article}

\usepackage{fullpage}

\usepackage{lmodern}
\usepackage[utf8]{inputenc}
\usepackage[T1]{fontenc}
\usepackage[USenglish]{babel}

\usepackage{amsmath, amssymb}

\usepackage{graphicx}
\usepackage{booktabs}

\usepackage{algorithm}
\usepackage[noend]{algpseudocode}

\algrenewtext{While}[1]{\algorithmicwhile\ #1\textbf{:}}
\algrenewtext{For}[1]{\algorithmicfor\ #1\textbf{:}}
\algrenewtext{ForAll}[1]{\algorithmicforall\ #1\textbf{:}}
\algrenewtext{If}[1]{\algorithmicif\ #1\textbf{:}}
\algrenewtext{ElsIf}[1]{\algorithmicelse\ \algorithmicif\ #1\textbf{:}}
\algrenewcommand\algorithmicrequire{\textbf{Input:}}
\algrenewcommand\algorithmicensure{\textbf{Output:}}

\algblockdefx[LoopWith]{LoopWith}{EndLoopWith}[1]{\algorithmicloop\ \textbf{with} #1\textbf{:}}{\algorithmicend\ \algorithmicloop}
\algtext*{EndLoopWith}

\algnewcommand{\InlineIf}[1]{\State \algorithmicif\ #1\textbf{:}}
\algnewcommand{\algorithmiccontinue}{\textbf{continue}}
\algnewcommand{\algorithmiclet}{\textbf{let}}
\algnewcommand{\Let}{\algorithmiclet\ }

\usepackage[round]{natbib}
\makeatletter
\newcommand{\citeobj}[1]{\ifNAT@numbers\citep{#1}\else\citet{#1}\fi}
\newcommand{\citeobjs}[2]{\ifNAT@numbers\citep{#1,#2}\else\citet{#1} and \citet{#2}\fi} 
\makeatother
\usepackage[%
  pdftitle={Revisiting Branch-Cut-and-Price for the Minimum Latency Problem},%
  pdfauthor={Francisco J.\ Soulignac},%
  colorlinks=true,%
  linkcolor=blue,%
  citecolor=blue,%
  urlcolor=blue]{hyperref}
\usepackage{doi}

\usepackage{subcaption}

\newcommand{\CPP}{C\nolinebreak\hspace{-.05em}\raisebox{.2ex}{\small\bf +}\nolinebreak\hspace{-.10em}\raisebox{.2ex}{\small\bf +}23}

\newtheorem{domrule}{Rule}

\newcommand{\Cost}{c}
\newcommand{\CustCount}{n}
\newcommand{\Position}{p}
\newcommand{\PositionSet}{P}
\newcommand{\TravelTime}{t}
\newcommand{\Vertex}{v}
\newcommand{\Wertex}{w}
\newcommand{\Arc}{a}
\newcommand{\Range}[1]{[\![#1]\!]}
\newcommand{\Network}{D}
\newcommand{\Path}{r}
\newcommand{\Sequence}[1]{\langle#1\rangle}
\newcommand{\Memory}{M}
\DeclareMathOperator{\Master}{MP}
\newcommand{\TourUniverse}{\Omega}
\newcommand{\Repetitions}{\alpha}
\newcommand{\DecisionVar}{y}
\newcommand{\FlowVar}{x}
\newcommand{\Profit}{\sigma}
\newcommand{\StateSet}{S}
\newcommand{\ArcSet}{A}
\newcommand{\Cut}{\kappa}
\newcommand{\CutSet}{\mathcal{K}}
\newcommand{\CutCoef}{\beta}
\newcommand{\CutRhs}{b}
\newcommand{\CutDual}{\mu}
\newcommand{\ArcDual}{\pi}
\newcommand{\DecisionVarVec}{\boldsymbol{y}}
\newcommand{\FlowVarVec}{\boldsymbol{x}}
\newcommand{\ArcDualVec}{\boldsymbol{\pi}}
\newcommand{\ProfitVec}{\boldsymbol{\sigma}}
\newcommand{\CutDualVec}{\boldsymbol{\mu}}
\newcommand{\CutCoefVec}{\boldsymbol{\beta}}
\newcommand{\RedCost}{\overline{\Cost}}
\newcommand{\OtherPath}{q}
\newcommand{\PricingLowerBound}{\overline{\LowerBound}}
\newcommand{\CustomerSet}{C}
\newcommand{\EntersSet}{\delta^-}
\newcommand{\LeavesSet}{\delta^+}
\newcommand{\LowerBound}{\mathit{lb}}
\newcommand{\UpperBound}{\mathit{ub}}
\newcommand{\RedUpperBound}{\overline{\UpperBound}}
\newcommand{\Tree}{\mathcal{F}}
\newcommand{\BackTree}{\mathcal{B}}
\newcommand{\RevNetwork}{\Network^{-1}}
\newcommand{\Label}{\ell}
\DeclareMathOperator{\CGGap}{{\tt cgGap}}
\DeclareMathOperator{\MinImprove}{{\tt minImprove}}
\DeclareMathOperator{\SoftCap}{{\tt softCap}}
\DeclareMathOperator{\HardCap}{{\tt hardCap}}
\DeclareMathOperator{\FewArcs}{{\tt fewArcs}}
\DeclareMathOperator{\Rounds}{{\tt rounds}}
\DeclareMathOperator{\Augmentations}{{\tt augmentations}}
\DeclareMathOperator{\NGSize}{{\tt ngSize}}
\DeclareMathOperator{\ExactEffort}{{\tt exactEffort}}
\DeclareMathOperator{\PeakFactor}{{\tt peakFactor}}
\newcommand{\WorkNetwork}{\Network_w}
\newcommand{\Threshold}{\tau}
\DeclareMathOperator{\EffortMin}{{\tt effortMin}}
\DeclareMathOperator{\EffortMax}{{\tt effortMax}}
\DeclareMathOperator{\SparseIters}{{\tt sparseIters}}
\DeclareMathOperator{\RaiseMax}{{\tt raiseMax}}
\newcommand{\Slack}{\theta}
\DeclareMathOperator{\SlackFactor}{{\tt thetaFactor}}
\DeclareMathOperator{\MaxCols}{{\tt maxCols}}
\newcommand{\AugSlack}{\vartheta}
\newcommand{\AugMin}{m}
\newcommand{\MemBound}{\eta}
\newcommand{\ExpGap}{\rm g}
\newcommand{\ExpTime}{\rm t}
\newcommand{\ExpTotal}{{\rm tot}}
\newcommand{\ExpRoot}{{\rm root}}
\newcommand{\ExpNodes}{\rm nd}
\newcommand{\ExpSpeed}{\times}
\newcommand{\ExpSep}{{\rm sep}}
\newcommand{\ExpCG}{{\rm cg}}
\newcommand{\ExpRelax}{\text{relax}}
\newcommand{\ExpSparse}{\text{sparse}}
\newcommand{\ExpExact}{\text{exact}}
\newcommand{\ExpSparsif}{{\rm sp}}
\newcommand{\ExpPricing}{{\rm pp}}
\newcommand{\ExpLP}{{\rm LP}}
\newcommand{\ExpIt}{\rm it}
\newcommand{\ExpUB}{{\rm ub}}
\newcommand{\ExpPH}{{\rm ph}}
\DeclareMathOperator{\AugStep}{{\tt augStep}}
\DeclareMathOperator{\CycleGoal}{{\tt cycleGoal}}
\DeclareMathOperator{\CapStep}{{\tt capStep}}
\newcommand{\Cycle}{h}
\newcommand{\VertexCount}{n_v}
\newcommand{\Chain}{\Gamma}
\DeclareMathOperator{\MaxCuts}{{\tt maxCuts}}
\DeclareMathOperator{\MinViolation}{{\tt minViolation}}
\DeclareMathOperator{\MinLSEC}{{\tt minLSEC}}
\DeclareMathOperator{\PurgeAge}{{\tt purgeAge}}
\DeclareMathOperator{\TabuLength}{{\tt tabuLength}}
\DeclareMathOperator{\TabuStart}{{\tt tabuStart}}
\DeclareMathOperator{\TabuIter}{{\tt tabuIter}}
\DeclareMathOperator{\TabuPatience}{{\tt tabuPatience}}
\DeclareMathOperator{\TabuSets}{{\tt tabuSets}}
\DeclareMathOperator{\SegLength}{{\tt segLength}}
\DeclareMathOperator{\SegStart}{{\tt segStart}}
\DeclareMathOperator{\SpreadCands}{{\tt spreadCands}}
\DeclareMathOperator{\ProbeCands}{{\tt probeCands}}
\DeclareMathOperator{\ProbePenalty}{{\tt probePenalty}}
\DeclareMathOperator{\HeurWork}{{\tt heurWork}}
\DeclareMathOperator{\HeurElem}{{\tt heurElem}}
\DeclareMathOperator{\CGPenalty}{{\tt cgPenalty}}
\DeclareMathOperator{\WarmPenalty}{{\tt warmPenalty}}

\title{Revisiting Branch-Cut-and-Price for the Minimum Latency Problem}

\author{Francisco J.\ Soulignac\\\normalsize \texttt{francisco.soulignac@unq.edu.ar}}

\date{\normalsize Universidad Nacional de Quilmes. Departamento de Ciencia y Tecnología. Bernal, Buenos Aires, Argentina.\\ CONICET-Universidad de Buenos Aires. Instituto de Investigación en Ciencias de la Computación (ICC). Buenos Aires, Argentina.}

\begin{document}

\maketitle

\begin{abstract}
The minimum latency problem (MLP) asks for a tour that minimizes the sum of the arrival times at the customers. It is a particular case of the time-dependent traveling salesman problem (TDTSP), in which the cost of an arc depends on its position in the tour. We revisit branch-cut-and-price algorithms for these problems to increase the size of the instances that can be solved exactly: we keep the scheme of previous works, but revise the implementation of its components. In particular, we propose a sparsification of the pricing problems based on dual costs, which adapts to the effort of solving an exact pricing problem; an augmentation of the ng-memories with cycles taken from the labeling tree; and a generalization of the lifted subtour elimination cuts. With these changes, our algorithm proves optimality for all the symmetric TSPLIB instances with up to $202$ locations and pr226, five of them for the first time.
\end{abstract}

\section{Introduction}

Time-dependent traveling salesman problems (TDTSPs) generalize the traveling salesman problem (TSP) by letting the cost of an arc depend on the moment at which it is traversed. The variants differ in how this moment is measured. In some, it is the instant at which the vehicle departs \citep{MalandrakiDaskinTS1992}; in others, it is the position of the arc in the tour \citep{Fox1973,Picard1978}. We study the latter: each arc $(\Vertex,\Wertex)$ has a cost $\Cost_{\Vertex\Wertex\Position}$ for every position $\Position$, and the goal is to find an elementary tour of minimum total cost. Hereafter, the TDTSP denotes this position-based problem.

The \emph{minimum latency problem} (MLP) is one of the most studied particular cases of the TDTSP. Given a depot and $\CustCount$ customers, the MLP asks for a tour that minimizes the sum of the latencies, where the latency of a customer is the time elapsed from the moment the vehicle leaves the depot until it reaches that customer. Since the travel time $\TravelTime_{\Vertex\Wertex}$ of the arc $(\Vertex,\Wertex)$ traversed at position $\Position$ is added to the latency of all the customers visited from that position on, the MLP is the TDTSP with $\Cost_{\Vertex\Wertex\Position}=(\CustCount+1-\Position)\TravelTime_{\Vertex\Wertex}$.

The MLP appears under several names, such as the \emph{traveling repairman problem} \citep{AfratiCosmadakisPapadimitriouPapageorgiouPapakostantinouRIA1986}, the \emph{delivery man problem} \citep{Lucena1990,Fischetti1993}, and the \emph{TSP with cumulative costs} \citep{Bianco1993}. The name \emph{minimum latency problem}, used here, is due to \citet{Blum1994}. In contrast with the server-oriented objective of the TSP, its customer-oriented objective makes the MLP relevant whenever average arrival or completion times matter, as in pizza delivery \citep{Fischetti1993,MendezDiaz2008}, machine scheduling \citep{Picard1978,Fischetti1993}, and disaster relief \citep{CampbellVandenbusscheHermannTS2008}. The same objective underlies many generalizations, including variants with multiple vehicles \citep{AngelBello2017,Lysgaard2014}, time windows \citep{Heilporn2010}, and profits \citep{Dewilde2013}, among others. Further generalizations are motivated by applications such as post-disaster road clearance \citep{Ajam2019} and home healthcare \citep{Akbari2023}.

The MLP is NP-hard, even in the plane \citep{Blum1994} or on trees with edge weights in $\{0,1\}$ \citep{Sitters2002}, and it is MAX-SNP-hard in general metric spaces \citep{Blum1994}, so arbitrarily good approximations cannot be expected. Beyond these worst-case results, the MLP is widely regarded as much harder than the TSP \citep{Blum1994,Sitters2002}: small changes in an instance may cause highly non-local changes in an optimal tour \citep{Blum1994}, which prevents the decomposition strategies that work for the TSP, where exact algorithms solve instances with tens of thousands of locations \citep{ApplegateBixbyChvatalCook2011} and heuristics handle up to ten million \citep{Helsgaun2009}. For the MLP, competitive metaheuristics \citep{Silva2012,Helsgaun2017,Santana2020} handle about a thousand customers, whereas exact methods are limited to about two hundred \citep{Bulhoes2018}.

The exact methods for the TDTSP and the MLP, which we review jointly, follow three trends. The first trend comprises enumerative algorithms, namely branch-and-bound algorithms with lower bounds obtained from Lagrangian relaxations \citep{Picard1978,Lucena1990,Bianco1993} or from combinatorial arguments \citep{Fischetti1993,Wu2004,BANGBAN2013}. The largest instances they solve have up to $60$ locations \citep{Fischetti1993}.

The second trend relies on polynomial-size models, such as the arc-position formulation of \citet{Picard1978}, whose linear relaxations are tightened with facets and valid inequalities in branch-and-cut algorithms \citep{MendezDiaz2008,MirandaBront2014}. These algorithms solve instances with about $55$ locations. Further polynomial-size formulations have been proposed, either without a computational study \citep{Fox1980}, or evaluated by their linear relaxations \citep{Gouveia1995,Godinho2014} or on small instances \citep{AngelBello2013}.

The third trend relies on branch-and-price to solve a set-partitioning formulation of exponential size, already introduced by \citet{Picard1978}, whose columns are non-elementary paths found by labeling. \citet{Bigras2008} propose a branch-and-price that forbids $k$-cycles for $k\le 4$ and adds robust cuts borrowed from the TSP and from node packing. \citet{Abeledo2012} forbid $k$-cycles for $k\le 5$, replace those cuts with robust cuts specific to the TDTSP, and add arc fixing by reduced cost, solving almost all symmetric TSPLIB instances with up to $107$ locations. Among the cuts of \citet{Abeledo2012}, the most relevant for our work are the lifted subtour elimination constraints and the admissible flow constraints. The former require a path to enter any set of customers early enough, and to leave it late enough, to cover all of them; the latter bound the flow entering a set of vertex-position states by the flow that can leave it. \citet{Roberti2014} use ng-tours \citep{Baldacci2011} as columns, that is, paths that may revisit a customer only if it has been forgotten according to ng-memories defined on vertices. They solve the problem at the root node, without branching, by growing the ng-memories until the lower bound is strong enough to enumerate once all the elementary paths that can improve the incumbent, reaching instances with up to $150$ locations. In their algorithm, the growth of the ng-memories plays the role of the cuts: after each column generation, the smallest cycle of the column with the largest value in an approximate primal solution is forbidden by adding its first vertex to the memories of the other vertices in it. Arcs are also periodically fixed by reduced cost.

The most efficient algorithm so far, due to \citet{Bulhoes2018}, belongs to this trend, and is the one we compare against. It solves each node as in \citeobj{Roberti2014}, but branches when the iterations stall, using strong branching on undirected edges, and generates columns by bidirectional labeling with a partial dominance rule. Its ng-memories are defined on arcs, so each increase of the memories removes fewer cycles than with vertex-based memories. To compensate, the memories grow using multiple cycles taken from multiple tours of the primal solution, and the algorithm can start in an aggressive mode that reproduces the vertex-based memories. This mode is necessary for some instances, but it makes the labeling expensive, so the algorithm then switches to a moderate mode, which forbids fewer cycles per augmentation, and rebuilds the ng-memories from scratch by solving multiple pricing problems. After each iteration, the algorithm tries to close the node by enumeration, aborted when the number of labels exceeds a limit. It solves instances with up to $195$ locations.

\subsection{Our contributions}

The algorithm of \citet{Bulhoes2018} is representative of what the generic solver VRPSolver \citep{Pessoa2020} implements for single-vehicle problems: ng-memories on arcs augmented with the cycles of the fractional solution of the master problem, bidirectional labeling, dual stabilization, arc elimination by reduced cost, enumeration, and strong branching. It can thus be regarded as a proxy for applying VRPSolver to the MLP today. The two differ in that VRPSolver can separate robust cuts through problem-specific routines and treats the ng-memory augmentation as one more round of cuts. Our algorithm follows the scheme of VRPSolver: after each column generation it separates robust cuts similar to those of \citet{Abeledo2012} and augments the ng-memories, it branches when the bound does not improve enough or the effort is excessive, and it enumerates to close the nodes whose bound is near the incumbent value. On top of this scheme, we propose several changes, some of which may carry over to generic solvers such as VRPSolver. Our main contributions are the following.

\begin{itemize}
\item \emph{Adaptive sparsification.} Many column generation algorithms, such as VRPSolver and ours, solve heuristic pricing problems first and then switch to the exact pricing for the remaining iterations. Following \citeobj{Soulignac2026}, we also sparsify the network during the exact stage: after each exact pricing, arc fixing with a reduced-cost threshold tighter than the valid one keeps only the most promising arcs, and the following pricing problems are solved heuristically on this network, which is much faster. The exact pricing on the complete network is solved again only when no columns are found. In \citet{Soulignac2026}, the threshold only grows, according to the number of sparsified pricing problems executed, until a last stage without sparsification, which may require many exact pricing problems on the complete network. Here, the threshold is controlled by the effort of each pricing, measured by the number of explored labels, so it tightens when the pricing becomes expensive and relaxes when it becomes cheap, instead of following a fixed schedule. As the scheme relies mostly on bounding, our labeling is monodirectional.
\item \emph{Fine but aggressive ng-augmentation.} We define the ng-memories on arc-position pairs, so a cycle is forbidden only from the position in which it starts. This selectivity matters in time-dependent problems, where the same cycle has a different cost at each position \citep{Soulignac2026}, but it makes each augmentation less aggressive than with the arc-based memories of \citet{Bulhoes2018}. To compensate, we take the cycles directly from the labeling tree, even from paths that do not reach the depot, instead of from the tours of a primal solution as \citet{Roberti2014} and \citet{Bulhoes2018} do. The labeling tree usually contains more cycles, and it can be recomputed after each augmentation without solving the master problem, so many augmentation rounds can be run for the same dual solution. We select the most promising cycles with a bounding scheme similar to that of the sparsification, whose threshold rises after the rounds that yield fewer cycles than expected; this keeps each round fast and prevents the ng-memories from growing so much that the number of labels explodes combinatorially.
\item \emph{Cuts and branching on positions.} Augmenting the ng-memories forbids cycles within tours, while robust cuts constrain the flow of the primal solution, so both complement each other. We generalize the lifted subtour elimination constraints of \citet{Abeledo2012} to require that every interval of consecutive positions of a tour, seen as a circuit, visits enough customers of a set. We separate them with an efficient heuristic, along with some of the admissible flow constraints of \citet{Abeledo2012}. Unlike VRPSolver, which at the root separates cuts only after the augmentation of the ng-memories tails off, we apply both after each column generation. In our experiments, the cuts considerably accelerate the resolution of some instances. Finally, we take advantage of the vertex-position states to branch on the position of each customer in the tour, aiming at more balanced trees.
\end{itemize}
We also implement acceleration techniques present in VRPSolver \citep{Pessoa2020}, such as dual stabilization \citep{Pessoa2018}, arc fixing by reduced cost \citep{Irnich2010}, and the removal of unpromising columns from the master problem. Beyond these techniques, we revisit the rules that govern how the components interact, such as when to stop a column generation, whether to enumerate, and whether to branch or to keep iterating, and we configure them to balance the effort spent in each component.

Together with the contributions above, these changes considerably extend the reach of exact methods. Within one day, our algorithm solves all the instances with up to $200$ locations and pr226, and in $51$ hours it solves gr202. In total, we prove optimality for five instances for the first time: d198, kroA200, kroB200, gr202, and pr226. Table~\ref{tab:history} compares our results with those of \citet{Abeledo2012}, \citet{Roberti2014}, and \citet{Bulhoes2018} within two days, using the reported times, and within one hour, after scaling the times to our CPU. We scale by single-thread performance: by $1935/413\approx 4.69$ for the Intel i5 M430 of \citet{Abeledo2012} and by $1935/940\approx 2.06$ for the Intel Xeon E5-2680 v3 of \citet{Bulhoes2018}, both according to \citet{Geekbench}, and by $1.5\cdot 2.06\approx 3.09$ for the Intel Xeon X7350 of \citet{Roberti2014}, where $1.5$ is the factor that \citet{Bulhoes2018} report with respect to their CPU. We remark that, within five days, \citet{Bulhoes2018} solve all the instances with up to $195$ locations.

\begin{table}[ht]
\centering
\caption{Exact algorithms with exponential-size models on symmetric TSPLIB instances. For each time limit, \emph{all} is the largest number of locations such that all the instances up to it were solved, and \emph{max} is the number of locations of the largest instance solved. The one-hour columns scale the reported times to our CPU (see text).}\label{tab:history}
\begin{tabular}{lcccc}
\toprule
 & \multicolumn{2}{c}{2 days} & \multicolumn{2}{c}{1 hour}\\
\cmidrule(lr){2-3}\cmidrule(lr){4-5}
Algorithm & all & max$^a$ & all & max$^a$ \\
\midrule
\citet{Abeledo2012} & 96  & 107 & 70  & 107 \\
\citet{Roberti2014} & 96  & 150 & 96  & 150 \\
\citet{Bulhoes2018} & 130 & 195 & 107 & 180 \\
\textbf{This paper} & 200 & 226 & 195 & 195 \\
\bottomrule
\end{tabular}
\par\smallskip
{\footnotesize $^a$ Each work stops at some instance size, so max is only a lower bound on what each algorithm can solve.}

\end{table}

\section{Problem statement and formulation}\label{sec:problem statement}

Throughout this article, we write $\Range{i,j}=[i,j]\cap\mathbb{N}$ and $\Range{j}=\Range{0,j}$ for $i,j\in\mathbb{R}$. An instance has a depot and $\CustCount$ \emph{customers}, i.e., $\CustCount+1$ \emph{locations}. The vertex set is $\Range{\CustCount+1}$: the depot appears twice, as the \emph{start depot} $0$ and the \emph{end depot} $\CustCount+1$, and the vertices in $\Range{1,\CustCount}$ are the customers. We define the TDTSP on a \emph{(position-expanded) network} $\Network=(\StateSet(\Network),\ArcSet(\Network))$, which is an acyclic digraph defined as follows. Its vertices, called \emph{states}, are the pairs $(\Vertex,\Position)$ representing that vertex $\Vertex$ is visited at position $\Position$: the start depot at position $0$, every customer at every position of $\Range{1,\CustCount}$, and the end depot at position $\CustCount+1$. Its arcs go from a state $(\Vertex,\Position)$ to a state $(\Wertex,\Position+1)$ with $\Wertex\neq\Vertex$. We write $(\Vertex\Wertex,\Position)$ for such an arc, which represents moving from $\Vertex$ to $\Wertex$ after $\Position$ other moves, and $\Cost_\Arc\in\mathbb{R}$ for the cost of an arc $\Arc$.

For simplicity, by a \emph{path} we mean a directed path of $\Network$ that starts at state $(0,0)$. Since consecutive states of a path have consecutive positions, we write it as the sequence $\Path=\Sequence{\Vertex_0,\ldots,\Vertex_k}$ of the vertices it visits, so that its sets of states and arcs are $\StateSet(\Path)=\{(\Vertex_\Position,\Position)\mid\Position\in\Range{k}\}$ and $\ArcSet(\Path)=\{(\Vertex_\Position\Vertex_{\Position+1},\Position)\mid\Position\in\Range{k-1}\}$. The \emph{cost} of $\Path$ is $\Cost(\Path)=\sum_{\Arc\in\ArcSet(\Path)}\Cost_\Arc$. A \emph{cycle} of $\Path$ is a subsequence $\Sequence{\Vertex_i,\ldots,\Vertex_j}$ with $i<j$ and $\Vertex_i=\Vertex_j$. A path is a \emph{tour} if it ends at state $(\CustCount+1,\CustCount+1)$, and it is \emph{elementary} if it has no cycles. As the inner states of a tour visit customers at the positions $1,\ldots,\CustCount$, an elementary tour visits every customer exactly once. The TDTSP asks for an elementary tour of minimum cost in $\Network$.

The ng-memories of \citet{Roberti2014} are associated with vertices, and those of \citet{Bulhoes2018} with ordered pairs of vertices. We associate them with the arcs of the network, so that a cycle can be forbidden only from the positions in which it starts. An \emph{ng-memory structure} $\Memory$ assigns to each arc $(\Vertex\Wertex,\Position)$ a set $\Memory(\Vertex\Wertex,\Position)\subseteq\Range{1,\CustCount}$ of customers, the \emph{ng-memory} of the arc. A path $\Path=\Sequence{\Vertex_0,\ldots,\Vertex_k}$ is \emph{$\Memory$-feasible} if each of its cycles $\Sequence{\Vertex_i,\ldots,\Vertex_j}$ traverses an arc whose ng-memory does not contain $\Vertex_i$, i.e., there is $\Position\in\Range{i,j-1}$ such that $\Vertex_i\notin\Memory(\Vertex_\Position\Vertex_{\Position+1},\Position)$. When $\Memory$ is clear from the context, we say that $\Path$ is \emph{ng-feasible}. Vertex-based and pair-based memories are the particular cases in which $\Memory(\Vertex\Wertex,\Position)$ depends only on $\Wertex$, or only on $\Vertex$ and $\Wertex$, respectively. The larger the ng-memories, the fewer the ng-feasible paths: if $\Memory(\Vertex\Wertex,\Position)\subseteq\Memory'(\Vertex\Wertex,\Position)$ for every arc, then every $\Memory'$-feasible path is $\Memory$-feasible. In particular, every elementary path is ng-feasible for every $\Memory$, as it has no cycles, and the ng-feasible paths for the structure in which every ng-memory contains all the customers are exactly the elementary ones.

Given a network $\Network$, an ng-memory structure $\Memory$, and a family $\CutSet$ of \emph{cuts}, where each cut $\Cut\in\CutSet$ is given by $\CutCoefVec^\Cut\in\mathbb{R}^{\ArcSet(\Network)}$ and $\CutRhs_\Cut\in\mathbb{R}$ and represents the linear inequality $\sum_{\Arc}\CutCoef^\Cut_\Arc\FlowVar_\Arc\ge\CutRhs_\Cut$ on the flow of the arcs, a lower bound for the TDTSP is obtained by solving the linear program that selects a convex combination of ng-feasible tours. Let $\TourUniverse(\Network,\Memory)$ be the set of ng-feasible tours, let $\Repetitions_{\Vertex\Path}$ be the number of visits of the tour $\Path$ to the customer $\Vertex$, let $\DecisionVar_\Path$ be the weight of $\Path$, and let $\FlowVar_\Arc$ be the flow of the arc $\Arc$:
\begin{align}
    & & \Master(\Network,\Memory,\CutSet)\colon \min &  \sum_{\Path \in \TourUniverse(\Network, \Memory)} \Cost(\Path) \DecisionVar_\Path \label{eq:obj}\\
    & & \textrm{s.t.} & \sum_{\Path \in \TourUniverse(\Network, \Memory)} \Repetitions_{\Vertex\Path} \DecisionVar_\Path = 1 & & \text{for every } \Vertex \in \Range{1,\CustCount}\label{eq:degree}\\
    & & & \FlowVar_\Arc = \sum_{\substack{\Path\in\TourUniverse(\Network,\Memory)\\\Arc\in\ArcSet(\Path)}}\DecisionVar_\Path & & \text{for every } \Arc\in\ArcSet(\Network)\label{eq:flow}\\
    & & & \sum_{\Arc\in\ArcSet(\Network)}\CutCoef^\Cut_\Arc\FlowVar_\Arc \geq \CutRhs_\Cut & & \text{for every } \Cut\in\CutSet\label{eq:cuts}\\
    & &     & \DecisionVar_\Path \geq 0  & & \text{for every }  \Path \in \TourUniverse(\Network, \Memory).\label{eq:domain}
\end{align}
Constraints~\eqref{eq:degree} ask for each customer to be visited once on average. Since every tour visits $\CustCount$ customers counting repetitions, they imply $\sum_{\Path}\DecisionVar_\Path=1$, so $\DecisionVarVec$ is indeed a convex combination of tours. Constraints~\eqref{eq:flow} define the flow of each arc as the total weight of the tours that traverse it. Constraints~\eqref{eq:cuts} impose the cuts, which must be satisfied by every elementary tour $\OtherPath$, i.e., $\sum_{\Arc\in\ArcSet(\OtherPath)}\CutCoef^\Cut_\Arc\ge\CutRhs_\Cut$ for every $\Cut\in\CutSet$; the cuts that we use are described in Section~\ref{sec:separation}. Thus, every elementary tour is feasible, so $\Master(\Network,\Memory,\CutSet)$ is a lower bound for the TDTSP (unless it is infeasible), and it does not decrease when the ng-memories grow, as $\TourUniverse(\Network,\Memory)$ shrinks, or when cuts are added to $\CutSet$. When the ng-feasible tours are exactly the elementary ones, every feasible solution is a convex combination of elementary tours, so $\Master(\Network,\Memory,\CutSet)$ equals the optimum of the TDTSP and its optimal solutions are the convex combinations of optimal tours. Thus the bound converges to the optimum without imposing integrality on $\DecisionVarVec$. Hereafter, we omit $\Network$, $\Memory$, and $\CutSet$ when they are clear from the context, and write $\Master$ and $\TourUniverse$.

The model is solved by column generation (Section~\ref{sec:column generation}). Let $\Profit_\Vertex$ and $\CutDual_\Cut\ge0$ be the dual values of constraints~\eqref{eq:degree} and~\eqref{eq:cuts} for each customer $\Vertex$ and each cut $\Cut$, respectively. Writing $\Profit_{\CustCount+1}=0$, let
\begin{displaymath}
 \ArcDual_\Arc=\Profit_\Wertex+\sum_{\Cut\in\CutSet}\CutDual_\Cut\CutCoef^\Cut_\Arc\quad\text{for every arc $\Arc=(\Vertex\Wertex,\Position)$}.
\end{displaymath}
As each visit to a customer corresponds to the arc that enters it, the \emph{reduced cost} of a tour $\Path$ is $\RedCost(\Path)=\Cost(\Path)-\sum_{\Arc\in\ArcSet(\Path)}\ArcDual_\Arc=\sum_{\Arc\in\ArcSet(\Path)}\RedCost_\Arc$, where $\RedCost_\Arc=\Cost_\Arc-\ArcDual_\Arc$. The \emph{pricing problem} asks for a tour $\Path\in\TourUniverse$ of minimum reduced cost. Hence, for any $\ArcDualVec$, it amounts to finding an ng-feasible tour of minimum cost in a network, which we solve by labeling (Section~\ref{sec:labeling}).

The dual values also provide a lower bound for the TDTSP. For all $\ProfitVec\in\mathbb{R}^\CustCount$ and $\CutDualVec\in\mathbb{R}^\CutSet_{\ge0}$, the \emph{Lagrangian bound}
\begin{equation}
 \PricingLowerBound(\ProfitVec,\CutDualVec)=\min_{\Path\in\TourUniverse}\RedCost(\Path)+\sum_{\Vertex\in\Range{1,\CustCount}}\Profit_\Vertex+\sum_{\Cut\in\CutSet}\CutDual_\Cut\CutRhs_\Cut \label{eq:pricing-lower-bound}
\end{equation}
is a lower bound on the cost of every elementary tour. Indeed, every elementary tour $\OtherPath$ belongs to $\TourUniverse$, visits each customer once, and satisfies every cut, so
\begin{equation}
 \Cost(\OtherPath)\ge\Cost(\OtherPath)-\sum_{\Cut\in\CutSet}\CutDual_\Cut\Bigl(\sum_{\Arc\in\ArcSet(\OtherPath)}\CutCoef^\Cut_\Arc-\CutRhs_\Cut\Bigr)=\RedCost(\OtherPath)+\sum_{\Vertex\in\Range{1,\CustCount}}\Profit_\Vertex+\sum_{\Cut\in\CutSet}\CutDual_\Cut\CutRhs_\Cut\ge\PricingLowerBound(\ProfitVec,\CutDualVec).\label{eq:lagrangian-tour}
\end{equation}
Since the bound holds for all such vectors, whether or not they are dual solutions of $\Master$, it is available at every iteration of the column generation; when $(\ProfitVec,\CutDualVec)$ is an optimal dual solution of $\Master$, it equals the optimum of $\Master$. Hereafter, we write $\PricingLowerBound$ when $\ProfitVec$ and $\CutDualVec$ are clear from the context.

\section{Algorithm overview}\label{sec:overview}

Our branch-cut-and-price (BCP) algorithm explores a branch-and-bound tree in best-bound order. Each node is defined by a network $\Network$, an ng-memory structure $\Memory$, a family $\CutSet$ of cuts, and bounds $\LowerBound$ and $\UpperBound$. Initially, $\Network$ is the network of the instance, $\Memory$ is the one induced by the ng-sets of the $\NGSize$ closest customers of each customer, as in \citeobjs{Roberti2014}{Bulhoes2018}, $\CutSet$ is empty, $\LowerBound=0$, and $\UpperBound$ is larger than the cost of an optimal tour, so that every optimal tour has cost below $\UpperBound$ and the algorithm finds one. Each child inherits $\Network$, $\Memory$, $\CutSet$, $\LowerBound$, and the columns of the restricted $\Master$ of its parent, and its network is further restricted by branching (Section~\ref{sec:branching}). After solving each exact pricing problem, we update $\LowerBound$ with its Lagrangian bound (Section~\ref{sec:problem statement}) if it is larger. In contrast, $\UpperBound$ is global: it is the cost of the best elementary tour found in the whole tree.

Algorithm~\ref{alg:solver} gives a high-level view of how each node is solved; its steps are detailed in the following sections. Each iteration attempts to close the gap $\UpperBound-\LowerBound$ by increasing $\LowerBound$ with column generation, separating cuts violated by the flow of the solution of the restricted $\Master$, reducing the network with arc fixing, augmenting the ng-memories, and performing an exact search over the elementary tours. Four decisions govern the method, and they are controlled by the following parameters, whose values are reported in Appendix~\ref{app:parameters}:
\begin{itemize}
 \item the column generation (Step~\ref{alg:solver:CG}) stops when $\LowerBound$ leaves at most a fraction $\CGGap$ of the gap between its value at the start of the column generation and the optimal value of the restricted $\Master$;
 \item the ng-memories are augmented in at most $\Rounds$ rounds (Steps~\ref{alg:solver:rounds start}--\ref{alg:solver:rounds end}), and each round finds the cycles to forbid by solving $\Augmentations$ pricing problems with a bounded labeling (Section~\ref{sec:labeling:bounded});
 \item the \emph{effort} of a labeling algorithm is the number of labels it explores (Section~\ref{sec:labeling}), and the rounds stop when the effort of the backward arc-fixing labeling (Step~\ref{alg:solver:VF2}) exceeds $\SoftCap$, or $\HardCap$ when $\Network$ has at most $\FewArcs$ arcs;
 \item the node branches (Step~\ref{alg:solver:loop end}) when the column generation closes less than a fraction $\MinImprove$ of the gap, or when the rounds stop by exceeding $\SoftCap$ and $\Network$ has more than $\FewArcs$ arcs.
\end{itemize}

\begin{algorithm}[tbh]
\caption{Solving a node of the branch-and-bound tree.}\label{alg:solver}
\begin{algorithmic}[1]
 \Require a network $\Network$, an ng-memory structure $\Memory$, a family $\CutSet$ of cuts, and bounds $\LowerBound$ and $\UpperBound$
 \Ensure either $\LowerBound\ge\UpperBound$, in which case the node is closed, or updated $\Network$, $\Memory$, $\CutSet$, and $\LowerBound<\UpperBound$ such that, if the input network has an elementary tour of cost below $\UpperBound$, then $\Network$ still contains an optimal one, in which case the node branches
 \While{$\LowerBound<\UpperBound$}\label{alg:solver:loop start}
  \State \textbf{Increase $\LowerBound$:} run the column generation (Section~\ref{sec:column generation}) to obtain a solution $(\DecisionVarVec,\FlowVarVec)$ of the restricted $\Master$ and dual values $(\ProfitVec,\CutDualVec)$; each pricing problem is solved with a forward labeling algorithm (Section~\ref{sec:labeling:basic}).\label{alg:solver:CG}
  \State \textbf{Separate cuts:} add to $\CutSet$ cuts violated by $\FlowVarVec$ (Section~\ref{sec:separation}).\label{alg:solver:separation}
  \State \textbf{Reduce $\Network$:} remove arcs by running a backward arc-fixing labeling with the forward labels of the last pricing as input (Section~\ref{sec:labeling:bounded}).\label{alg:solver:VF}
  \For{$\Rounds$ rounds}\label{alg:solver:rounds start}
   \State \textbf{Augment $\Memory$:} run the ng-memory augmentation method $\Augmentations$ times, with the last backward labels as input (Section~\ref{sec:memory augmentation}).\label{alg:solver:DNA}
   \State \textbf{Reduce $\Network$:} remove arcs by running a forward arc-fixing labeling with the last backward labels as input, and then a backward one with the new forward labels as input (Section~\ref{sec:labeling:bounded}).\label{alg:solver:VF2}
   \InlineIf{the effort of the backward arc-fixing labeling exceeds $\SoftCap$ (or $\HardCap$ if $\Network$ has at most $\FewArcs$ arcs)} stop the rounds.\label{alg:solver:rounds end}
  \EndFor
  \State \textbf{Exact search:} \textbf{if} $\Network$ has at most $\FewArcs$ arcs, run a forward exact search with a limited effort, with the last backward labels as input (Section~\ref{sec:labeling:exact}); \textbf{if} it finishes, set $\LowerBound=\UpperBound$, updating $\UpperBound$ if a better tour is found; \textbf{otherwise}, remove the arcs that appear in no enumerated path.\label{alg:solver:enumerate}
  \State \textbf{Branch?:} \textbf{return} if the column generation of Step~\ref{alg:solver:CG} closed less than a fraction $\MinImprove$ of the gap $\UpperBound-\LowerBound$ that it had before it, or if the rounds exceeded $\SoftCap$ and $\Network$ has more than $\FewArcs$ arcs.\label{alg:solver:loop end}
 \EndWhile
\end{algorithmic}
\end{algorithm}

From a high-level perspective, our method is similar to those of \citet{Bulhoes2018} and \citet{Pessoa2020}. The main differences, and the reasons that motivated them, are the following.
\begin{itemize}
 \item We do not run the column generation until convergence (Step~\ref{alg:solver:CG}). As the ng-memories grow right afterwards, the bound obtained at convergence is soon superseded, so paying for the tailing-off of the column generation is not worthwhile. The Lagrangian bound is valid for any dual values, so stopping early does not compromise the bound.
 \item We augment the ng-memories with the cycles of the ng-feasible paths of small reduced cost, instead of those of the tours in the primal solution of the restricted $\Master$ (Step~\ref{alg:solver:DNA}). As the column generation stops before convergence, the primal solution is not optimal, and its cycles need not be those that limit the bound. Instead, the paths of small reduced cost are those that would enter the restricted $\Master$ in the next column generation, and they provide many cycles per augmentation.
 \item We perform several rounds of augmentation with the same dual values, before solving the restricted $\Master$ again (Steps~\ref{alg:solver:rounds start}--\ref{alg:solver:rounds end}). Hence, each column generation is followed by many augmentations, and we branch when it closes less than a fraction $\MinImprove$ of the gap ($10\%$ in our experiments). In contrast, \citet{Bulhoes2018} and \citet{Pessoa2020} branch when the gap decreases by less than about 2\% for a few consecutive iterations, each of which performs a single augmentation or cut round after a converged column generation.
 \item We run a forward and a backward arc-fixing labeling after each round (Step~\ref{alg:solver:VF2}). Besides reducing the network and providing the input labels for the next round and the exact search, the effort of the backward arc-fixing labeling serves as an estimate of the effort of the labeling algorithm with the augmented ng-memories. This allows us to stop the augmentation, and to branch, before paying for a column generation that is too expensive, whereas \citet{Bulhoes2018} and \citet{Pessoa2020} branch when the labeling algorithm exceeds a time threshold during the column generation.
 \item We separate cuts at every iteration, regardless of the augmentation of the ng-memories (Step~\ref{alg:solver:separation}). In contrast, \citet{Pessoa2020} separate robust cuts at the root only after the augmentation of the ng-memories tails off, while \citet{Bulhoes2018} do not use cuts.
 \item We run the exact search, and avoid branching even if the augmentation exceeds $\SoftCap$, only when $\Network$ has at most $\FewArcs$ arcs. With more arcs, the exact search would almost surely stop early without fixing arcs. With fewer, we bet on solving the node with the exact search in the next one or two iterations, which is usually much cheaper than strong branching followed by solving both children.
\end{itemize}
There are also many differences in how we implement each of these steps. The most important is that we apply an adaptive sparsification method to accelerate the column generation, which is why we solve each pricing problem with a monodirectional labeling algorithm instead of the bidirectional ones of \citet{Bulhoes2018} and \citet{Pessoa2020}. We discuss and motivate each of these differences in the corresponding sections.

\section{Labeling}\label{sec:labeling}

Given a network $\Network$, an ng-memory structure $\Memory$, and arc duals $\ArcDualVec$, labeling algorithms explore a tree $\Tree(\Network,\Memory,\ArcDualVec)$ of the ng-feasible paths of $\Network$ to find tours of minimum reduced cost. We omit the arguments that are clear from the context. Each node of $\Tree$ is implemented by a \emph{label}, which stores a pointer to the label of its parent instead of the whole path; unless otherwise stated, we use nodes, labels, and the paths they represent interchangeably. A node is \emph{explored} when the algorithm attempts to generate its label, even if the node is discarded afterwards. As the labeling algorithms we use are similar to those of \citet{Roberti2014}, \citet{Bulhoes2018}, and \citet{Pessoa2020}, and they are described in detail by \citet{Soulignac2026} for a related problem, we describe them succinctly.

\subsection{Basic labeling}\label{sec:labeling:basic}

\paragraph{Forward labeling.} It explores the tree $\Tree$ whose root is $\Sequence{0}$ and that has a node for each ng-feasible path $\Path=\Sequence{\Vertex_0,\ldots,\Vertex_\Position}$, whose parent is obtained by removing $\Vertex_\Position$. Besides the pointer to the label of its parent, the label $\Label$ of $\Path$ stores the \emph{position} $\Position(\Label)=\Position$, the \emph{last vertex} $\Vertex(\Label)=\Vertex_\Position$, the \emph{reduced cost} $\RedCost(\Label)=\RedCost(\Path)$, and the \emph{memory} $\Memory(\Label)$ that contains the customers $\Vertex\neq\Vertex_\Position$ that belong to the ng-memory of every arc traversed by $\Path$ since its last visit to $\Vertex$. Hence, $\Path+\Sequence{\Wertex}$ is ng-feasible if and only if $\Wertex\notin\Memory(\Label)\cap\Memory(\Vertex_\Position\Wertex,\Position)$, where $\Path+\Sequence{\Wertex}$ denotes the extension of $\Path$ with the arc $(\Vertex_\Position\Wertex,\Position)$.

The forward labeling explores $\Tree$ in breadth-first order. A label $\Label'$ is \emph{dominated} by a label $\Label$ when every ng-feasible tour that extends $\Label'$ can be replaced by one that extends $\Label$ without increasing the reduced cost, so dominated labels can be pruned without losing optimality. We use the following standard rule.

\begin{domrule}\label{rule:dominance}
 If $\Position(\Label)=\Position(\Label')$, $\Vertex(\Label)=\Vertex(\Label')$, $\RedCost(\Label)\le\RedCost(\Label')$, and $\Memory(\Label)\subseteq\Memory(\Label')$, then $\Label$ dominates $\Label'$.
\end{domrule}

Dominance is not applied to tours, so that each run can provide many tours of negative reduced cost. We apply the forward labeling to solve pricing problems of the column generation (Step~\ref{alg:solver:CG} of Algorithm~\ref{alg:solver}).

\paragraph{Backward labeling.} It is the forward labeling applied on the network $\RevNetwork$ obtained from $\Network$ by reversing its arcs and swapping the roles of the depots, keeping the ng-memory of each arc. The reverse of each path of $\RevNetwork$ is a directed path of $\Network$ that ends at state $(\CustCount+1,\CustCount+1)$, which we call a \emph{backward path} of $\Network$. We write $\BackTree(\Network,\Memory,\ArcDualVec)=\Tree(\RevNetwork,\Memory,\ArcDualVec)$, regarding its nodes as backward paths, and we call its labels \emph{backward labels}.

\paragraph{Relax-ng labeling.} It is the forward labeling in which Rule~\ref{rule:dominance} is applied without the condition $\Memory(\Label)\subseteq\Memory(\Label')$. Thus, at most one label survives for each state, so it is much faster, but heuristic. We still compute the value of~\eqref{eq:pricing-lower-bound} with the minimum reduced cost it finds, and write $\PricingLowerBound$ for it, even though it may overestimate the Lagrangian bound (as the pricing problem is not exact, it is not used to update $\LowerBound$). We apply it to solve pricing problems of the column generation (Step~\ref{alg:solver:CG} of Algorithm~\ref{alg:solver}).

\subsection{Bounded labeling}\label{sec:labeling:bounded}

Given a tree $\BackTree$ of backward labels and a bound $\RedUpperBound$ on the reduced cost, the \emph{bounded labeling} runs the forward labeling, but it discards each path $\Path$ for which $\BackTree$ has no backward path $\OtherPath$ starting at the last state of $\Path$ such that the tour $\Path\oplus\OtherPath$ obtained by \emph{merging} $\Path$ and $\OtherPath$ is ng-feasible and $\RedCost(\Path\oplus\OtherPath)<\RedUpperBound$.

The bounded labeling does not discard any path of $\Tree(\Network,\Memory',\ArcDualVec)$ that extends to an ng-feasible tour of reduced cost below $\RedUpperBound$, as long as $\Memory(\Arc)\subseteq\Memory'(\Arc)$ for every arc $\Arc$ and, if $\BackTree(\Network,\Memory,\ArcDualVec)$ was computed with a bounded labeling, its bound is not smaller than $\RedUpperBound$.

Decreasing $\RedUpperBound$ speeds up the bounded labeling, which then finds fewer tours, or none at all. Even so, it may still keep a significant number of paths, all of which merge into ng-feasible tours of reduced cost below $\RedUpperBound$. Hence, the cycles of these paths belong to tours of small reduced cost, which are those that we want to forbid when augmenting the ng-memories (Step~\ref{alg:solver:DNA} of Algorithm~\ref{alg:solver}).

\paragraph{Arc-fixing labeling.} It is the bounded labeling that also records the last arc of every path that merges into an ng-feasible tour of reduced cost below $\RedUpperBound$, including the paths that are dominated afterwards, and then removes the arcs of $\Network$ that are not recorded. It runs in both directions; when running backwards, $\BackTree$ is replaced by a tree of forward labels. In our implementation, a merge is more expensive than a dominance check, so the arc-fixing labeling, which merges paths that the bounded labeling discards by dominance alone, is slower. Hence, we use the bounded labeling whenever no arcs need to be removed.

Following \citeobj{Irnich2010}, we take $\RedUpperBound=\UpperBound-\sum_{\Vertex\in\Range{1,\CustCount}}\Profit_\Vertex-\sum_{\Cut\in\CutSet}\CutDual_\Cut\CutRhs_\Cut$, the bound on the reduced cost of the tours of cost below $\UpperBound$: by~\eqref{eq:lagrangian-tour}, every elementary tour of cost below $\UpperBound$ has reduced cost below $\RedUpperBound$, so none of its arcs is removed. Hereafter, $\RedUpperBound$ denotes this value, unless otherwise stated. We remark that, with this $\RedUpperBound$, the arc-fixing labeling solves a pricing problem exactly, so it updates $\LowerBound$ with its $\PricingLowerBound$; in particular, the next column generation of Algorithm~\ref{alg:solver} starts from the bound reached by the augmentations (Step~\ref{alg:solver:DNA}). We apply the arc-fixing labeling to reduce the network (Steps~\ref{alg:solver:VF} and~\ref{alg:solver:VF2} of Algorithm~\ref{alg:solver}), where the tree obtained by each arc-fixing labeling is the input of the next one in the opposite direction. With a smaller $\RedUpperBound$, the arc-fixing labeling becomes a heuristic that keeps only the most promising arcs, which we exploit to sparsify the network during the column generation (Section~\ref{sec:column generation}). The pricing problems on the sparsified network are then heuristic, and, as with the relax-ng labeling, $\PricingLowerBound$ is only an estimate.

To accelerate the subsequent labelings, whenever arcs are removed (by arc fixing, the exact search, or branching), we run an ng-memory cleaner similar to that of \citet{Soulignac2026}, which removes a customer from the ng-memory of an arc when this does not change the ng-feasible tours of the network (Appendix~\ref{app:cleaner}). It is less effective than the reduction of \citet{Bulhoes2018}, which rebuilds the ng-memories by solving several pricing problems, but much faster, as it requires a breadth-first search over the network in each direction.

\subsection{Exact search}\label{sec:labeling:exact}

The \emph{exact search} adapts the bounded labeling, with $\RedUpperBound$ as in the arc-fixing labeling, to find an elementary tour of minimum cost among those of cost below $\UpperBound$. It differs in two aspects. First, it explores only elementary paths, so the memory of a label is the set of customers visited by its path. Second, its labels also store the cost $\Cost(\Label)=\Cost(\Path)$, and Rule~\ref{rule:dominance} is applied with $\Cost(\Label)\le\Cost(\Label')$ in place of $\RedCost(\Label)\le\RedCost(\Label')$, while the reduced cost is still used for the merges. Indeed, two paths that visit the same customers and end at the same state have the same completions, but their costs and reduced costs may be ordered differently because of the dual values of the cuts, so dominance by reduced cost could discard every optimal tour.

The exact search stops when it explores more than $\ExactEffort$ times the labels explored by the pricing problems of the last column generation, so that a failed search costs at most about as much as another column generation. Unlike the fixed limit of $10^7$ labels of \citet{Bulhoes2018}, this limit adapts to the instance: it allows exploring far fewer labels on small instances, and far more on large ones. The exact search is a bet on closing the node without another column generation, which is lost if the limit is reached. As the levels of $\Tree$ shrink once their size peaks, this limit is ignored when the last level has fewer than $\PeakFactor$ times the labels of the largest one: at this point, the bet is likely to be won, and stopping would waste the effort already spent.

If the exact search finishes, it returns an elementary tour of minimum cost among those of cost below $\UpperBound$, if any. Otherwise, the last fully explored level of $\Tree$ contains a prefix of an optimal tour of cost below $\UpperBound$, if such a tour exists, so the arcs before this level that belong to none of its paths can be removed, and the effort spent is not wasted. We apply the exact search with the last backward labels as input (Step~\ref{alg:solver:enumerate} of Algorithm~\ref{alg:solver}) only when $\Network$ has at most $\FewArcs$ arcs. With more arcs, it would stop after exploring few levels of the labeling tree $\Tree$, removing almost no arcs, so its effort would be wasted.

\section{Column generation}\label{sec:column generation}

Algorithm~\ref{alg:cg} implements Step~\ref{alg:solver:CG} of Algorithm~\ref{alg:solver}, which increases $\LowerBound$ by column generation. It is based on the sparsification technique of \citet{Soulignac2026}, which aims at solving as few pricing problems as possible on the complete network $\Network$. Both methods proceed in rounds, each of which starts with a pricing problem on $\Network$ followed by a sparsification. Within a round, \citet{Soulignac2026} sparsifies again whenever the bound progresses enough, whereas we do so only when the pricing problems become expensive. Between rounds, \citet{Soulignac2026} relaxes the threshold by advancing through a fixed sequence of stages, the last of which has no sparsification, whereas we tighten or relax it according to the effort of the pricing problems, and we stop at the first pricing problem on $\Network$ that meets the stopping criterion.

Each pricing problem adds to the restricted $\Master$ up to $\MaxCols$ tours of negative reduced cost. After a heuristic stage with the relax-ng labeling (Step~\ref{alg:cg:relax}), the pricing problem on $\Network$ that starts each round of the exact stage either stops the column generation or is followed by a sparsification: a backward arc-fixing labeling with a threshold $\Threshold$ smaller than $\RedUpperBound$ yields a sparse network $\WorkNetwork$, on which the next pricing problems are solved heuristically (Section~\ref{sec:labeling:bounded}). The round ends when a pricing problem meets the $\CGGap$ criterion according to its $\PricingLowerBound$ (Step~\ref{alg:cg:round}); recall that $\PricingLowerBound$ is only an estimate when the pricing problem is solved on a sparsified network or with the relax-ng labeling.

\begin{algorithm}[tbh]
\caption{Column generation (Step~\ref{alg:solver:CG} of Algorithm~\ref{alg:solver}).}\label{alg:cg}
\begin{algorithmic}[1]
 \Require a network $\Network$, an ng-memory structure $\Memory$, a restricted $\Master$, a threshold $\Threshold$, and the lower bound $\LowerBound$
 \Ensure the updated restricted $\Master$, $\LowerBound$, and $\Threshold$, and the forward labels of the last pricing problem
 \State Solve pricing problems with a relax-ng labeling until $\PricingLowerBound$ meets the $\CGGap$ criterion.\label{alg:cg:relax}
 \LoopWith{$\WorkNetwork=\Network$} \Comment{a round starts whenever $\WorkNetwork=\Network$}
  \State Solve a pricing problem on $\WorkNetwork$ with a forward labeling.\label{alg:cg:pricing}
  \If{$\PricingLowerBound$ meets the $\CGGap$ criterion} \Comment{end of a round}\label{alg:cg:round}
   \State Tighten (relax) $\Threshold$ if the first sparsified pricing had effort above $\EffortMax$ (below $\EffortMin$).\label{alg:cg:adjust}
   \State \algorithmicif\ $\WorkNetwork=\Network$\textbf{:} \textbf{return}; \algorithmicelse\textbf{:} \Let $\WorkNetwork=\Network$ and \algorithmiccontinue.\label{alg:cg:exit}
  \EndIf
   \If{$\WorkNetwork=\Network$, or the first and last sparsified pricings had effort $>\EffortMax$}\label{alg:cg:sparsify}
   \State Run a backward arc-fixing labeling on $\WorkNetwork$ with threshold $\Threshold$. \Comment{sparsification}
  \EndIf
 \EndLoopWith
\end{algorithmic}
\end{algorithm}

The threshold depends on a parameter $\Slack\in(0,1)$, which the algorithm adjusts according to the effort of the sparsified pricing problems, measured relative to the last pricing problem on $\Network$. The upper limit $\EffortMax$ keeps each sparsified pricing problem cheap. The lower limit $\EffortMin$ prevents $\WorkNetwork$ from becoming so sparse that the round ends after a few pricing problems, forcing another pricing problem on $\Network$. When the first sparsified pricing problem of a round exceeds $\EffortMax$, the round sparsifies again after each sparsified pricing problem that exceeds it (Step~\ref{alg:cg:sparsify}). We implement the threshold as $\Threshold=\RedCost(\Path^*)+\Slack_k(\RedUpperBound-\RedCost(\Path^*))$, where $\Path^*$ is a tour of minimum reduced cost found by the last pricing problem, $\Slack_k=\Slack\cdot\max\{0,1-k/\SparseIters\}$, and $k$ is the number of pricing problems of the round that added tours. Hence, the threshold approaches $\RedCost(\Path^*)$ as the round progresses, so that each sparsification is more aggressive than the previous one and fixes more than a few additional arcs, reaching the desired effort range quickly, yet gently enough not to remove all the tours of negative reduced cost, which would require a new pricing problem on $\Network$. At the end of each round, the threshold is tightened by dividing $\Slack$ by $\SlackFactor^{\max\{1,s-1\}}$, where $s$ is the number of sparsifications of the round, so that it quickly enters the range in which the effort lies between $\EffortMin$ and $\EffortMax$. Conversely, it is relaxed by multiplying $\Slack$ by $\SlackFactor$ once per order of magnitude by which the effort fell below $\EffortMin$, at most $\RaiseMax$ times (Step~\ref{alg:cg:adjust}). No single value of $\Slack$ is adequate for the whole execution, as the effort depends on the dual values; the adjustment tracks this dependence. Moreover, $\Slack$ is inherited by the next column generations and by the children of the node, so it also adapts to the instance.

\subsection{Additional acceleration techniques}

We also use the following techniques to accelerate the column generation.
\begin{itemize}
 \item \emph{Dual stabilization.} The dual values passed to the pricing problems are smoothed with the automatic stabilization of \citet{Pessoa2018}, keeping separate stability centers for the pricing problems on $\Network$ and for the heuristic ones, and starting each round from the former.
 \item \emph{Compaction.} The restricted $\Master$ is compacted whenever its number of columns exceeds a limit, as solving it may take longer than a sparsified pricing problem. It keeps the columns of smallest reduced cost and those of zero reduced cost in some recent iteration and, to avoid cycling, it is applied only if the value of the restricted $\Master$ decreased or $\LowerBound$ increased since the previous one.
 \item \emph{Warm start.} Each column generation starts with the columns that are no longer ng-feasible and with the cuts relaxed, all of them penalized by $\WarmPenalty\cdot(\UpperBound-\LowerBound)$; the penalties are raised to $\UpperBound$ at the end of the heuristic stage. Moreover, every row of the restricted $\Master$ has artificial variables, which bound the dual values.
\end{itemize}

\section{Ng-memory augmentation}\label{sec:memory augmentation}

Each augmentation (Step~\ref{alg:solver:DNA} of Algorithm~\ref{alg:solver}) runs a bounded labeling with the last backward labels as input, which is valid because the ng-memories only grow. As in the sparsification, its upper bound is $\RedCost(\Path^*)+\AugSlack(\RedUpperBound-\RedCost(\Path^*))$, where $\Path^*$ is a tour of minimum reduced cost found by the last backward arc-fixing labeling and $\AugSlack\in(0,1]$. It then forbids the minimal cycles, i.e., those that contain no other cycle, of the paths of the resulting tree $\Tree$. As the cost of a cycle depends on its position, it may be attractive at one position and irrelevant at the others \citep{Soulignac2026}. Hence, we forbid each cycle only from the positions in which it starts in $\Tree$, by adding its first vertex to the ng-memories of its arcs.

Recall that a smaller upper bound speeds up the bounded labeling, but yields fewer cycles (Section~\ref{sec:labeling:bounded}). We thus aim at the smallest $\AugSlack$ that still yields enough cycles: the $s$-th augmentation after each column generation takes $\AugSlack=\min\{1,\AugMin_s+\AugStep\}$, where $\AugMin_s=0$ at the root, and it raises $\AugMin_s$ to $\AugSlack$ when it yields fewer than $\CycleGoal$ cycles. We keep a separate value for each $s$, with $\AugMin_s\ge\AugMin_{s-1}$, because in practice the later augmentations, which face ng-memories already augmented with the same dual values, yield fewer cycles. Like $\Slack$, the values $\AugMin_s$ are inherited by the children of the node.

Forbidding all the cycles may increase the effort of the labeling considerably, as the number of labels grows combinatorially with the size of their memories. To control this size, let $\MemBound(0,0)=0$ and
\begin{displaymath}
 \MemBound(\Wertex,\Position+1)=\max_{\Arc=(\Vertex\Wertex,\Position)\in\ArcSet(\Network)}\min\bigl\{|\Memory(\Arc)\setminus\{\Wertex\}|,\ \MemBound(\Vertex,\Position)+[\Vertex\in\Memory(\Arc)]\bigr\}.
\end{displaymath}
When a label is extended through an arc $\Arc=(\Vertex\Wertex,\Position)$, its memory keeps only customers of $\Memory(\Arc)\setminus\{\Wertex\}$, and the only customer it can gain is $\Vertex$, when $\Vertex\in\Memory(\Arc)$. Hence, every forward label $\Label$ satisfies $|\Memory(\Label)|\le\MemBound(\Vertex(\Label),\Position(\Label))$, although the bound may be loose; we define $\MemBound$ analogously for the backward labels. Each augmentation forbids the cycles one at a time, skipping those that would raise the forward or the backward $\MemBound$ by more than $\CapStep$ at some state with respect to its value when the augmentation started. As recomputing $\MemBound$ after forbidding each cycle is too expensive, we update it only along the arcs of the cycle, which underestimates its growth, and we recompute it at the end of the augmentation; hence, the cap is heuristic. Whereas \citet{Roberti2014} and \citet{Bulhoes2018} fix a limit for each vertex, on the size of its ng-memory and on the number of customers whose ng-memory contains an arc entering it, respectively, we limit the growth of $\MemBound$ in each augmentation and evaluate its effect with the backward arc-fixing labeling after each round (Section~\ref{sec:overview}).

Since some cycles are skipped, we forbid first those of smallest reduced cost per arc, $\RedCost(\Cycle)/|\Cycle|$, where $\RedCost(\Cycle)$ and $|\Cycle|$ are the total reduced cost and the number of arcs of the cycle $\Cycle$. Forbidding cheap cycles is more likely to raise $\LowerBound$, while dividing by $|\Cycle|$ accounts for the ng-memories that each cycle enlarges, and thus for its share of the cap.

\section{Cuts and separation}\label{sec:separation}

The cuts that we use (Constraints~\eqref{eq:cuts}) are expressed in terms of the flow $\FlowVar(\ArcSet)=\sum_{\Arc\in\ArcSet}\FlowVar_\Arc$ of a set $\ArcSet$ of arcs. For a set $\StateSet$ of states, let $\EntersSet(\StateSet)$ and $\LeavesSet(\StateSet)$ be the sets of arcs that enter and leave $\StateSet$, respectively. Both families below bound the flow through the boundary of a \emph{rectangle} $\CustomerSet\times\PositionSet$, i.e., the set of states of the customers of $\CustomerSet$ at the positions of $\PositionSet$, which allows us to separate them within the same framework. We leave the other cuts of \citet{Abeledo2012} ($r$-cycle elimination, unitary admissible flow, and triangle clique) out of our algorithm.
\begin{description}
\item[Lifted subtour elimination constraints (LSEC).] Let $\CustomerSet$ be a set of customers and $\PositionSet$ a \emph{circular range} of $\CustCount+1-|\CustomerSet|$ positions, i.e., consecutive positions of $\Range{1,\CustCount}$ when $1$ follows $\CustCount$. The remaining $|\CustomerSet|-1$ positions cannot hold all the customers of $\CustomerSet$, so every elementary tour visits a state of $\StateSet=\CustomerSet\times\PositionSet$. As the tour starts at $(0,0)\notin\StateSet$, it traverses an arc of $\EntersSet(\StateSet)$. Hence,
\begin{displaymath}
 \FlowVar(\EntersSet(\StateSet))\ge1.
\end{displaymath}
The constraints of \citet{Abeledo2012} are the particular case in which $\PositionSet$ is a prefix $\Range{1,\CustCount+1-|\CustomerSet|}$ or a suffix $\Range{|\CustomerSet|,\CustCount}$, i.e., the rectangle is next to a depot. We also consider the classical subtour elimination constraints, in which $\PositionSet=\Range{1,\CustCount}$.
\item[Admissible flow constraints (AFC).] Let $\CustomerSet$ be a set of customers, $\StateSet=\CustomerSet\times\Range{1,\CustCount}$, $\PositionSet$ a set of positions, and $\PositionSet'$ the union of $\Range{\Position,\Position+|\CustomerSet|-1}$ for $\Position\in\PositionSet$. An elementary tour that enters $\StateSet$ at a state of $\CustomerSet\times\PositionSet$, say of position $\Position$, visits at most $|\CustomerSet|$ consecutive states of $\StateSet$, so it leaves $\StateSet$ from a state of $\CustomerSet\times\Range{\Position,\Position+|\CustomerSet|-1}\subseteq\CustomerSet\times\PositionSet'$. Moreover, different entries are followed by different exits. Hence, if $\ArcSet$ is the set of arcs that enter $\StateSet$ at a state of $\CustomerSet\times\PositionSet$ and $\ArcSet'$ the set of arcs that leave $\StateSet$ from a state of $\CustomerSet\times\PositionSet'$,
\begin{displaymath}
 \FlowVar(\ArcSet')\ge\FlowVar(\ArcSet).
\end{displaymath}
\citet{Abeledo2012} define them for every set of states, not necessarily a rectangle, and every set of arcs entering it; we restrict them to rectangles to keep a common framework.
\end{description}

Both families are separated heuristically from the solution of the restricted $\Master$ obtained by the column generation (Step~\ref{alg:solver:CG} of Algorithm~\ref{alg:solver}). As in \citeobj{Abeledo2012}, the AFC are separated by a maximum flow over rectangles, whose customers are taken from the cycles of the tours of the solution. \citet{Abeledo2012} observe that the separation of the LSEC is NP-hard, and tackle it with MIPs truncated by a node limit; we resort instead to a tabu search over the sets of customers (Appendix~\ref{app:separation}).

Each separation adds at most $\MaxCuts$ of the cuts violated by more than $\MinViolation$, reserving $\MinLSEC$ places for the LSEC, and purges the cuts whose dual was zero in the last $\PurgeAge$ separations. The cuts are local: each node inherits those of its parent, but the cuts of different nodes are not shared.

\section{Branching}\label{sec:branching}

We apply strong branching following a scheme similar to those of \citet{Bulhoes2018} and \citet{Pessoa2020}, which build on \citet{RopkePiCG2012} and \citet{PecinPessoaPoggiUchoaMPC2017}, but branching on the position of a customer: given a customer $\Vertex$ and a position $k$, the left child forbids visiting $\Vertex$ after position $k$, and the right child forbids visiting it up to $k$. Both children only remove arcs of the network, so the cuts and the labeling algorithms are unaffected, and the ng-memories are cleaned afterwards (Appendix~\ref{app:cleaner}). The decision is taken in three phases of increasing cost and accuracy, each of which keeps fewer candidates than the previous one: (1) a cheap score selects $\SpreadCands$ candidates, favoring the customers whose position is the least determined in the solution of the restricted $\Master$; (2) the LP of the restricted $\Master$ selects $\ProbeCands$ of them, seeking to maximize the bound that the known columns can attain; and (3) a fast heuristic column generation, which decreases the upper bound that those columns give, selects the one to branch on.

\paragraph{Phase 1.} Let $m_p$ be the total value of the tours of the solution of the restricted $\Master$ that visit $\Vertex$ at position $p$. For a position $k$, let $D_L(k)=\sum_{p>k}m_p(p-k)$ and $D_R(k)=\sum_{p\le k}m_p(k+1-p)$ be the displacement that the values $m_p$ must undergo to satisfy the left and the right branch, respectively; both are large when the positions of $\Vertex$ in the solution are far apart, that is, when its position is poorly determined. Each customer takes the position $k$ that maximizes the harmonic mean of $D_L(k)$ and $D_R(k)$, and we select the $\SpreadCands$ customers with the largest value.

\paragraph{Phase 2.} For each candidate, we solve the LP of the restricted $\Master$ of each child, penalizing the columns that violate the branch by $\ProbePenalty\cdot(\UpperBound-\LowerBound)$. We select the $\ProbeCands$ candidates with the largest product of the increases of both children over the lower bound $\LowerBound$ of the node. We penalize infeasible columns instead of removing them because, without them, the LP is usually infeasible and there would be nothing to compare.

\paragraph{Phase 3.} For each remaining candidate, we run the column generation of both children using only the relax-ng labeling (Step~\ref{alg:cg:relax} of Algorithm~\ref{alg:cg}), penalizing the infeasible columns so that the initial value of the restricted $\Master$ exceeds by $\CGPenalty\cdot(\UpperBound-\LowerBound)$ the largest bound reached by the relax-ng labeling at the node and its ancestors. The candidate with the largest product of increases over $\LowerBound$ is selected. As $\UpperBound-\LowerBound$ shrinks with the depth of the node, so does the gap that the column generation has to cover. The decision is thus faster, at the cost of some precision, where it matters least.

\section{Experimental results}\label{sec:experiments}

We implemented our BCP algorithm in \CPP{}, using HiGHS 1.15.1 as the LP solver.\footnote{Source code and supplementary results are available at \url{https://github.com/fsoulignac/mlp-release}} We ran the experiments with the parameter values of Appendix~\ref{app:parameters}, on a single thread of a workstation equipped with an AMD Ryzen 5 5600 CPU@$3.5$GHz and $16$GB of RAM, running Debian through WSL on Windows 11. The time limit is two days and the memory limit is $8$GB. We consider all the symmetric instances of TSPLIB with up to $202$ locations and pr226, and all the asymmetric instances of TSPLIB with fewer than $256$ locations, the limit of our implementation. We omit ts225 and tsp225: their particular structures defeat the algorithm, since in preliminary runs with earlier versions the gap barely decreased beyond what the root node closes. We do not attempt larger instances because gr202 already exceeds the time limit and the memory limit leaves little room: in some of the largest instances, it interrupts the enumeration, which forces further column generations and distorts the results.

\subsection{Main results}

Table~\ref{tab:bulhoes} compares our method against that of \citet{Bulhoes2018}, the current state of the art among exact methods for the MLP. According to \citet{Geekbench}, the single-thread performance of our CPU is $1935/940\approx 2.06$ times that of the Intel Xeon E5-2680 v3 CPU@$2.5$GHz used in their experiments. We therefore scale their times by $940/1935$ and leave ours unchanged, to simplify future comparisons with this paper. The table shows gr202 and pr226 and the instances that take \citet{Bulhoes2018} more than $600$ seconds after scaling, since these demanding instances are the ones that our algorithm aims to improve. All of them are symmetric TSPLIB instances. The comparison on the remaining instances of \citet{Bulhoes2018} is in Appendix~\ref{app:asymmetric}, which also reports our results on the asymmetric instances, for which we have no method to compare against. \citet{Bulhoes2018} report two parameterizations, with time limits of two and five days ($23.3$ and $58.3$ hours after scaling), and the table shows the better of the two results.

For each instance, the table gives the optimum (Opt) and, for each method, the gaps $\ExpGap_0$ and $\ExpGap_\ExpRoot$ (in percentage) of the lower bound after the first column generation and at the end of the root node, the root time $\ExpTime_\ExpRoot$, the number of nodes $\ExpNodes$, and the total time $\ExpTime_\ExpTotal$, all in seconds. The speedup $\ExpSpeed$, in the last column, is the ratio between the total time of \citet{Bulhoes2018} and ours. When an instance reaches the time limit, $\ExpTime_\ExpTotal$ shows the final gap in parentheses, and the speedup is a lower bound since it uses the limit. The instances with superscript $a$ come from the 5-day parameterization of \citet{Bulhoes2018}. We start from an upper bound one unit above the cost of the best known solution, which is optimal in all the instances of the table (Appendix~\ref{app:asymmetric}). For kroA150, kroB150, and rat195 (superscript $b$), \citet{Bulhoes2018} start from a worse upper bound, which gives us an advantage; Appendix~\ref{app:asymmetric} reports our results for these instances with their initial upper bound, which are slightly worse but still show a comparable improvement.

\begin{table}[t]
\centering
\small
\setlength{\tabcolsep}{2.5pt}
\caption{Comparison with \citet{Bulhoes2018}.}\label{tab:bulhoes}
\begin{tabular}{@{}lr rrrrr rrrrr r@{}}
\toprule
 & & \multicolumn{5}{c}{Bulh\~oes et al.} & \multicolumn{5}{c}{Proposed} & \\
\cmidrule(lr){3-7}\cmidrule(lr){8-12}
Instance & Opt & $\ExpGap_0$ & $\ExpGap_\ExpRoot$ & $\ExpTime_\ExpRoot$ & $\ExpNodes$ & $\ExpTime_\ExpTotal$ & $\ExpGap_0$ & $\ExpGap_\ExpRoot$ & $\ExpTime_\ExpRoot$ & $\ExpNodes$ & $\ExpTime_\ExpTotal$ & $\ExpSpeed$\\
\midrule
rat99 & 57\,986 & 1.59 & 0.63 & 475 & 3 & 1\,030 & 2.47 & 0.50 & 138 & 3 & 227 & 4.5\\
eil101 & 27\,513 & 2.26 & 0.71 & 1\,601 & 3 & 2\,020 & 3.66 & 0.78 & 129 & 3 & 286 & 7.1\\
gr120 & 363\,454 & 2.86 & 0.96 & 3\,411 & 11 & 25\,699 & 4.03 & 0.69 & 782 & 7 & 2\,779 & 9.2\\
pr124 & 3\,154\,346 & 4.86 & 0.00 & 18\,876 & 1 & 18\,876 & 9.50 & 0.00 & 301 & 1 & 301 & 63\\
ch130 & 349\,874 & 2.31 & 0.53 & 1\,220 & 3 & 2\,529 & 3.49 & 0.66 & 424 & 3 & 744 & 3.4\\
pr136$^{a}$ & 6\,199\,268 & 4.70 & 0.27 & 21\,895 & 15 & 91\,016 & 6.33 & 0.00 & 749 & 1 & 749 & 122\\
gr137 & 4\,061\,498 & 2.70 & 1.09 & 3\,932 & 15 & 21\,250 & 3.64 & 0.37 & 1\,598 & 3 & 2\,446 & 8.7\\
pr144 & 3\,846\,137 & 4.53 & 0.00 & 1\,976 & 1 & 1\,976 & 9.52 & 0.00 & 756 & 1 & 756 & 2.6\\
kroA150$^{b}$ & 1\,825\,769 & 1.72 & 0.65 & 2\,348 & 15 & 30\,302 & 2.64 & 0.00 & 845 & 1 & 845 & 36\\
kroB150$^{a}$$^{b}$ & 1\,786\,546 & 3.70 & 1.48 & 6\,496 & 23 & 142\,569 & 5.13 & 0.00 & 1\,078 & 1 & 1\,078 & 132\\
pr152$^{a}$ & 5\,064\,566 & 5.16 & 1.66 & 18\,868 & 3 & 136\,536 & 10.44 & 0.00 & 573 & 1 & 573 & 238\\
u159 & 2\,972\,030 & 2.66 & 0.38 & 9\,658 & 3 & 10\,414 & 3.85 & 0.00 & 1\,722 & 1 & 1\,722 & 6.0\\
si175 & 1\,808\,532 & 0.37 & 0.02 & 11\,112 & 3 & 11\,661 & 1.15 & 0.00 & 1\,817 & 1 & 1\,817 & 6.4\\
brg180 & 174\,750 & 5.77 & 0.00 & 1\,629 & 1 & 1\,629 & 6.78 & 0.00 & 486 & 1 & 486 & 3.3\\
rat195$^{b}$ & 218\,632 & 0.87 & 0.37 & 1\,715 & 11 & 27\,114 & 1.95 & 0.00 & 2\,548 & 1 & 2\,548 & 11\\
d198$^{a}$ & 1\,186\,049 & 4.88 & 3.44 & 13\,327 & 17 & (2.89\%) & 6.19 & 1.11 & 3\,062 & 11 & 36\,059 & $>$5.8\\
kroA200$^{a}$ & 2\,672\,437 & 2.70 & 1.25 & 15\,620 & 18 & (0.77\%) & 3.93 & 1.03 & 3\,600 & 9 & 28\,946 & $>$7.3\\
kroB200$^{a}$ & 2\,669\,515 & 3.34 & 0.86 & 29\,849 & 15 & (0.62\%) & 4.85 & 1.13 & 3\,400 & 31 & 43\,668 & $>$4.8\\
gr202 & 2\,909\,247 & -- & -- & -- & -- & -- & 3.96 & 1.33 & 2\,427 & 72 & (0.30\%) & --\\
pr226 & 7\,196\,869 & -- & -- & -- & -- & -- & 17.41 & 5.82 & 3\,635 & 17 & 84\,194 & --\\
\bottomrule
\end{tabular}
\par\smallskip
{\footnotesize $^a$ 5-day run. $^b$ Worse initial upper bound.}

\end{table}

\begin{figure}[ht]
\centering
\begin{subfigure}[t]{0.32\textwidth}
\centering
\includegraphics[width=\textwidth]{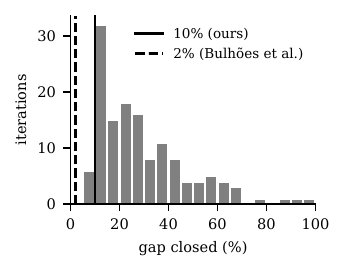}
\caption{Root node}
\end{subfigure}
\hfill
\begin{subfigure}[t]{0.32\textwidth}
\centering
\includegraphics[width=\textwidth]{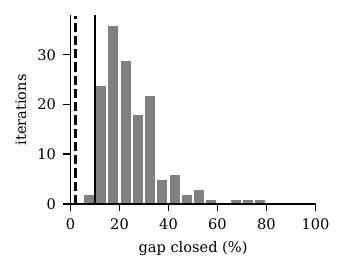}
\caption{First iteration after branching}
\end{subfigure}
\hfill
\begin{subfigure}[t]{0.32\textwidth}
\centering
\includegraphics[width=\textwidth]{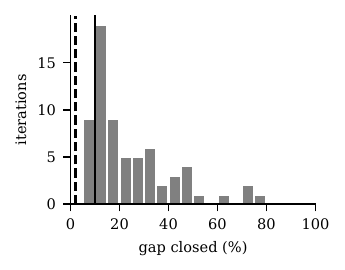}
\caption{Later iterations after branching}
\end{subfigure}
\caption{Histograms of the percentage of the gap $\UpperBound-\LowerBound$ that an iteration closes, relative to the gap at its start. The solid line marks the threshold $\MinImprove=10\%$ below which we branch, while the dashed line marks the $2\%$ used by \citet{Bulhoes2018}}
\label{fig:improvement}
\end{figure}

Our algorithm is faster than that of \citet{Bulhoes2018} on every instance of the table, solving the previously open instances d198, kroA200, kroB200, and pr226 in less than one day. It also solves the open instance gr202 in two days and $3$ hours, leaving a gap of $0.30\%$ within the two-day limit. As the algorithms differ in many components, it is unclear how much of the improvement is due to each change. At the root node, our $\ExpGap_0$ is worse in all the instances, since we start from smaller ng-memories and the first column generation stops earlier. Nevertheless, the gap $\ExpGap_\ExpRoot$ at the end of the root node is in general comparable to that of \citet{Bulhoes2018}, and it is reached in a much shorter time $\ExpTime_\ExpRoot$, so the trade-off is clearly favorable. This also holds beyond the root node, where the time per node is much lower, while never exploring more nodes in the instances solved by both methods. Both observations are consistent with our ng-augmentation and the separation of cuts. On the one hand, as the ng-memories are defined on the arcs of the position-expanded network, each cycle is forbidden only from the positions where it is relevant, which better targets the position-dependent nature of the problem and yields a more focused and less aggressive augmentation of each cycle. On the other hand, several cycles are taken from the bounded labeling tree, so the augmentation as a whole is aggressive. In addition, the rounds of augmentation after each column generation allow us to close more of the gap with the same dual solution, before running another column generation. The separation of the cuts further helps to raise the lower bound. Figures~\ref{fig:improvement}(a)--(c) illustrate this trend at the root node, at the first iteration of the nodes created by branching, and at their later iterations: most iterations close more than the $10\%$ of the gap required by $\MinImprove$ in the column generation of the iteration, far above the $2\%$ that \citet{Bulhoes2018} use as threshold in a different scheme. Finally, the small number of nodes suggests that the branching decisions are effective.

\subsection{Cuts}

To evaluate whether the robust cuts are worthwhile, we solve the instances of Table~\ref{tab:bulhoes} with the cuts disabled and every other parameter unchanged, and we compare against the results with cuts. In addition to the measures of Table~\ref{tab:bulhoes}, Table~\ref{tab:cuts} reports the number of column generations $\ExpCG$ and the time $\ExpTime_\ExpSep$ spent separating cuts, both at the root node, and the time $\ExpTime_{\ArcDualVec}$ spent computing the dual values for the pricing problems throughout the execution. Two caveats apply to this comparison. First, the implementation supports position-dependent cuts even when they are disabled, so each computation of the dual values takes $O(n^3)$ time instead of the $O(n)$ that a cut-free implementation would need; $\ExpTime_{\ArcDualVec}$ gives an idea of how much a specialized implementation could save. Second, the parameters were tuned with the cuts enabled, and they may not be good choices otherwise. The results without cuts should therefore not be read as what the algorithm can achieve in that setting, and they provide only indirect evidence on the benefit of the cuts. For this purpose, a comparison of the total times of the instances that can be solved within a limit of six hours is enough: we solve end to end only the instances with up to $180$ locations, for which the limit is far above the time that the algorithm needs with cuts, and we compare only the root nodes of the larger ones.

\begin{table}[t]
\centering
\small
\setlength{\tabcolsep}{2.5pt}
\caption{Impact of the cuts: results with and without them.}\label{tab:cuts}
\begin{tabular}{lrrrrrrrrrrrrr}
\toprule
 & \multicolumn{7}{c}{With cuts} & \multicolumn{6}{c}{Without cuts}\\
\cmidrule(lr){2-8}\cmidrule(lr){9-14}
Instance & $\ExpGap_\ExpRoot$ & $\ExpTime_\ExpRoot$ & $\ExpTime_\ExpSep$ & $\ExpCG$ & $\ExpNodes$ & $\ExpTime_\ExpTotal$ & $\ExpTime_{\ArcDualVec}$ & $\ExpGap_\ExpRoot$ & $\ExpTime_\ExpRoot$ & $\ExpCG$ & $\ExpNodes$ & $\ExpTime_\ExpTotal$ & $\ExpTime_{\ArcDualVec}$\\
\midrule
rat99 & 0.50 & 138 & 2 & 7 & 3 & 227 & 9 & 0.59 & 125 & 7 & 3 & 219 & 5\\
eil101 & 0.78 & 129 & 2 & 6 & 3 & 286 & 12 & 0.48 & 232 & 9 & 3 & 424 & 6\\
gr120 & 0.69 & 782 & 3 & 9 & 7 & 2\,779 & 44 & 0.86 & 494 & 8 & 13 & 4\,465 & 26\\
pr124 & 0.00 & 301 & 3 & 5 & 1 & 301 & 21 & 2.08 & 552 & 9 & 5 & 1\,860 & 54\\
ch130 & 0.66 & 424 & 4 & 7 & 3 & 744 & 43 & 0.48 & 558 & 10 & 3 & 789 & 28\\
pr136 & 0.00 & 749 & 4 & 8 & 1 & 749 & 34 & 1.50 & 272 & 4 & 33 & 10\,765 & 112\\
gr137 & 0.37 & 1\,598 & 4 & 11 & 3 & 2\,446 & 94 & 1.35 & 250 & 5 & 7 & 2\,963 & 88\\
pr144 & 0.00 & 756 & 5 & 6 & 1 & 756 & 34 & 5.25 & 298 & 3 & 5 & 4\,976 & 134\\
kroA150 & 0.00 & 845 & 4 & 7 & 1 & 845 & 62 & 0.00 & 755 & 8 & 1 & 757 & 40\\
kroB150 & 0.00 & 1\,078 & 4 & 8 & 1 & 1\,078 & 86 & 2.27 & 391 & 4 & 17 & 4\,479 & 118\\
pr152 & 0.00 & 573 & 6 & 4 & 1 & 573 & 28 & 4.45 & 388 & 3 & 42 & (1.98\%) & 636\\
u159 & 0.00 & 1\,722 & 13 & 10 & 1 & 1\,722 & 141 & 0.00 & 1\,273 & 10 & 1 & 1\,273 & 64\\
si175 & 0.00 & 1\,817 & 12 & 6 & 1 & 1\,817 & 153 & 0.00 & 2\,455 & 9 & 1 & 2\,455 & 152\\
brg180 & 0.00 & 486 & 6 & 4 & 1 & 486 & 19 & 0.00 & 366 & 4 & 1 & 366 & 15\\
rat195 & 0.00 & 2\,548 & 18 & 10 & 1 & 2\,548 & 279 & 0.39 & 912 & 6 & -- & -- & --\\
d198 & 1.11 & 3\,062 & 12 & 5 & 11 & 36\,059 & 1\,125 & 3.84 & 845 & 3 & -- & -- & --\\
kroA200 & 1.03 & 3\,600 & 22 & 7 & 9 & 28\,946 & 2\,507 & 1.69 & 1\,654 & 5 & -- & -- & --\\
kroB200 & 1.13 & 3\,400 & 17 & 7 & 31 & 43\,668 & 2\,507 & 1.24 & 2\,255 & 7 & -- & -- & --\\
gr202 & 1.33 & 2\,427 & 32 & 5 & 72 & (0.30\%) & 7\,164 & 1.38 & 1\,809 & 5 & -- & -- & --\\
pr226 & 5.82 & 3\,635 & 21 & 4 & 17 & 84\,194 & 5\,013 & 15.31 & 1\,370 & 2 & -- & -- & --\\
\bottomrule
\end{tabular}

\end{table}

Adding cuts changes the pricing problems and the lower bound, so the column generations of both configurations are not comparable and the branch-and-bound trees differ. Hence, when the total times $\ExpTime_\ExpTotal$ are not far apart, we cannot claim that the cuts are better or worse, since the difference may be an effect of the configuration of the algorithm. For instance, changing $\ExactEffort$ could make si175 run fewer column generations before attempting the exact search for the first time with the cuts enabled, and changing $\MinImprove$ and $\SoftCap$ could make eil101 branch earlier, or gr120 branch later, when the cuts are disabled. Thus, when the total time with cuts is between half and twice the total time without them, all we can say is that the cuts do not seem to pay off in every instance. On the other hand, in pr124, pr136, pr144, kroB150, and pr152 the total time with cuts is less than a fourth of the time without them, and pr152 does not even finish within the limit without them. In these instances, the cuts close the gap at the root node, whereas without them the algorithm must branch, and the total time grows far more than the configuration can explain. In the larger instances, where only the root nodes are compared, the cuts also yield a considerably smaller gap at the end of the root node in d198 and pr226. Since the effect of the cuts is clear in many instances and their cost is moderate in the others, we regard them as beneficial for the algorithm as a whole.

\subsection{Sparsification}

To observe the contribution of the sparsification, we compare the cost of one column generation of the root node with and without it. For each instance that branches, we take its root node immediately before branching and run one more column generation, which the algorithm does not run. This way, the column generation takes place after the ng-memories have been increased and several arcs have been fixed, so it is somewhat demanding, and it is still a column generation that the algorithm could have run. Table~\ref{tab:sparsification} reports, for the relax-ng ($\ExpRelax$), sparsified ($\ExpSparse$), and exact ($\ExpExact$) stages, the number of pricing problems ($\ExpIt$) and their total time ($\ExpTime_\ExpPricing$). It also reports the time $\ExpTime_\ExpSparsif$ spent on sparsifying, the time $\ExpTime_\ExpLP$ spent on solving the LPs, the time $\ExpTime_{\ArcDualVec}$ spent on computing the dual values, and the total time $\ExpTime_\ExpCG$ of the column generation, all in seconds. The last column reports the speedup of the column generation, including the relax-ng stage. Without sparsification, we solve the exact pricing problems with the same monodirectional labeling to keep the implementation unchanged, although a bidirectional labeling would be better suited in that setting.

The sparsification makes the column generation significantly faster. The difference lies in the exact pricing problems, whose number drops considerably, at the expense of hundreds of sparsified pricing problems, each of which is much cheaper than an exact one. The saving is larger when the exact pricing dominates the time without sparsification, as in gr120 and gr137. The additional iterations are not free: in the largest instances, solving the LPs and computing the dual values takes between $44\%$ and $60\%$ of the time, and becomes a new efficiency bottleneck in the sparsified setting. Sparsifying also has a moderate cost. The gain thus depends on how many exact pricing problems are saved and how many sparsified ones are paid. This is why we keep the effort of the sparsified pricing problems in the interval $[\EffortMin,\EffortMax]$: the upper limit keeps each sparsified pricing problem cheap, and the lower limit prevents us from repeating many exact pricing problems, while keeping each sparsified one significant as a heuristic.

\begin{table}[t]
\centering
\small
\setlength{\tabcolsep}{2pt}
\caption{Cost of one column generation with and without sparsification.}\label{tab:sparsification}
\begin{tabular}{l@{\hspace{6pt}}rr@{\hspace{6pt}}rr@{\hspace{6pt}}rr@{\hspace{6pt}}rrrr@{\hspace{6pt}}rr@{\hspace{6pt}}rrr@{\hspace{6pt}}r}
\toprule
 & & & \multicolumn{8}{c}{With sparsification} & \multicolumn{5}{c}{Without sparsification} &\\
\cmidrule(lr){4-11}\cmidrule(lr){12-16}
 & \multicolumn{2}{c}{$\ExpRelax$} & \multicolumn{2}{c}{$\ExpSparse$} & \multicolumn{2}{c}{$\ExpExact$} & $\ExpTime_\ExpSparsif$ & $\ExpTime_\ExpLP$ & $\ExpTime_{\ArcDualVec}$ & $\ExpTime_\ExpCG$ & \multicolumn{2}{c}{$\ExpExact$} & $\ExpTime_\ExpLP$ & $\ExpTime_{\ArcDualVec}$ & $\ExpTime_\ExpCG$ & $\ExpSpeed$\\
\cmidrule(lr){2-3}\cmidrule(lr){4-5}\cmidrule(lr){6-7}\cmidrule(lr){12-13}
Instance & $\ExpIt$ & $\ExpTime_\ExpPricing$ & $\ExpIt$ & $\ExpTime_\ExpPricing$ & $\ExpIt$ & $\ExpTime_\ExpPricing$ & & & & & $\ExpIt$ & $\ExpTime_\ExpPricing$ & & & & \\
\midrule
rat99 & 64 & 0 & 198 & 3 & 16 & 11 & 3 & 3 & 1 & 23 & 82 & 56 & 2 & 0 & 62 & 2.7\\
eil101 & 142 & 2 & 234 & 3 & 20 & 8 & 3 & 4 & 1 & 24 & 104 & 42 & 3 & 1 & 50 & 2.1\\
gr120 & 123 & 3 & 459 & 48 & 18 & 158 & 24 & 10 & 3 & 257 & 198 & 1\,685 & 8 & 2 & 1\,710 & 6.7\\
ch130 & 154 & 4 & 282 & 8 & 18 & 14 & 5 & 14 & 3 & 54 & 116 & 90 & 11 & 2 & 111 & 2.1\\
gr137 & 134 & 2 & 456 & 92 & 16 & 198 & 39 & 19 & 6 & 376 & 214 & 2\,557 & 13 & 3 & 2\,598 & 6.9\\
d198 & 988 & 77 & 679 & 171 & 15 & 263 & 108 & 427 & 116 & 1\,245 & 256 & 4\,727 & 348 & 69 & 5\,297 & 4.3\\
kroA200 & 349 & 44 & 845 & 94 & 28 & 83 & 36 & 199 & 86 & 592 & 299 & 894 & 152 & 43 & 1\,169 & 2.0\\
kroB200 & 439 & 57 & 553 & 56 & 17 & 47 & 19 & 184 & 58 & 458 & 203 & 558 & 138 & 32 & 815 & 1.8\\
gr202 & 563 & 60 & 1\,187 & 118 & 18 & 47 & 16 & 272 & 165 & 734 & 436 & 1\,116 & 190 & 112 & 1\,521 & 2.1\\
pr226 & 601 & 125 & 589 & 184 & 15 & 169 & 74 & 625 & 102 & 1\,380 & 248 & 2\,638 & 498 & 67 & 3\,398 & 2.5\\
\bottomrule
\end{tabular}

\end{table}

\section{Conclusions}\label{sec:conclusions}

In this paper we revisited branch-cut-and-price algorithms for the TDTSP and, in particular, for the MLP. At a high level, our algorithm follows the scheme of \citet{Bulhoes2018}, which is representative of the generic solver VRPSolver \citep{Pessoa2020}; the differences lie in how each component is designed.

The effort-based adaptive sparsification, applied when solving each column generation, is the contribution with the widest applicability. It does not rely on position-dependent costs, and it can be incorporated into any branch-cut-and-price algorithm whose pricing problems are solved by labeling and that fixes arcs by reduced cost, as VRPSolver does. Compared with the sparsification of \citet{Soulignac2026}, the threshold now adapts to the effort of each pricing problem, measured by the number of labels, instead of following a fixed schedule. Evaluating its effect on other problems, whether time-dependent or not, and within a generic solver such as VRPSolver is a natural next step.

The remaining contributions are designed for the position-expanded network, and they complement those of \citet{Soulignac2026}. The first is a more aggressive augmentation of the ng-memories: instead of taking the cycles from a few tours, those of low reduced cost as in \citeobj{Soulignac2026} or those of a primal solution as in \citeobjs{Roberti2014}{Bulhoes2018}, we take them from the labeling tree, which contains many more cycles and compensates for the slower growth of the memories defined on arc-position pairs. The second is the generalization of the lifted subtour elimination constraints of \citet{Abeledo2012}, which, together with some of their admissible flow constraints, complements the ng-augmentation: while the memories forbid cycles within each tour, the cuts bound the flow of the solution as a whole. Since the cuts describe the structure of a tour, they apply to any position-dependent problem, where combining them with the ng-augmentation may be worthwhile. Together with branching on positions, these components allowed us to solve five instances for the first time and all the symmetric TSPLIB instances that we tested with up to $195$ locations in less than an hour.

Even with these improvements, instances with slightly more than $195$ locations remain very hard: with only a few additional locations, the time grows from less than an hour to several hours, and gr202 is the hardest of them. This suggests that structural properties of the instances, rather than their size alone, play a role, and that exploring further cuts or other strategies may help. Instances ts225 and tsp225, which we left out of this study, are an extreme case: in preliminary runs, the gap decreased very slowly. Besides the remaining cuts of \citet{Abeledo2012} and the search for new ones, we believe that studying whether the generalized lifted subtour elimination constraints define facets is worthwhile: \citet{Abeledo2012} prove that their lifted subtour elimination constraints do, so it is natural to conjecture that ours do too.

\section*{Use of AI tools}
During the preparation of this work, the author used Claude (Anthropic; Claude Code with Claude Sonnet 5.5) to assist with the literature review, the preparation of the manuscript, the development of the source code, and the documentation needed to reproduce the results. The code was developed iteratively from a pre-existing human-written code base, with AI-generated portions reviewed and revised by the author. The author provided the scientific content, methodological decisions, experimental results, and interpretations, and takes full responsibility for the content of the article.

\appendix

\section{Separation of LSEC}\label{app:separation}

A set $\CustomerSet$ of customers and a circular range $\PositionSet$ of $\CustCount+1-|\CustomerSet|$ positions define an LSEC violated by the solution $(\DecisionVarVec,\FlowVarVec)$ of the restricted $\Master$ if $\FlowVar(\EntersSet(\CustomerSet\times\PositionSet))<1$. When $\CustomerSet$ is given, we find its most violated LSEC by scanning all the circular ranges $\PositionSet$. To find the sets $\CustomerSet$, we consider a length $\ell$ and a starting position $s$, which we vary in steps with the aim of diversifying the cuts. We use two strategies: tabu searches that look for the set of $\ell$ customers that minimizes this flow over the range $\PositionSet$ that starts at $s$, for $\ell=3,3+\TabuLength,\ldots$ up to $\CustCount$ and $s$ every $\TabuStart$ positions; and the sets of customers that a tour of the solution visits at the positions $\Range{s,s+\ell-1}$, for $\ell=3,3+\SegLength,\ldots$ up to $\CustCount$ and $s$ every $\SegStart\cdot\ell$ positions. In each separation, both grids are shifted by its index modulo their steps, so that successive separations explore other lengths and positions.

Each tabu search starts from a tour of the solution that repeats a customer at the positions of $\PositionSet$; the initial set consists of the customers that the tour does not visit at $\PositionSet$, resized to $\ell$ greedily by adding or removing the customer that changes the flow the least. We consider the tours by decreasing value of $\DecisionVarVec$. Each iteration swaps a customer of $\CustomerSet$ with one outside it, choosing the best swap that is not tabu or that improves the best value found; both customers are then tabu for $\max\{\ell/4,3\}$ iterations. The search stops after $\TabuIter$ iterations, or after $\TabuPatience$ iterations without improving. We stop considering tours when the searches have found $\TabuSets$ violated sets, or when a tour gives none among the $\MaxCuts$ most violated found so far.

\section{Ng-memory cleaner}\label{app:cleaner}

A customer $z\in\Memory(\Vertex\Wertex,\Position)$ is \emph{needed} if some tour has a cycle $\Sequence{z,\ldots,z}$ that traverses $(\Vertex\Wertex,\Position)$ and such that $z$ belongs to the ng-memory of all its arcs. Otherwise, removing $z$ from $\Memory(\Vertex\Wertex,\Position)$ does not change the ng-feasibility of any tour. The cleaner keeps only the needed customers. We call an arc \emph{$z$-marked} if $z$ belongs to its ng-memory. For each state $(\Vertex,\Position)$, let $\Chain^+(\Vertex,\Position)$ be the set of customers $z$ for which some path that ends at $(\Vertex,\Position)$ visits $z$ and has only $z$-marked arcs afterwards. Symmetrically, $\Chain^-(\Vertex,\Position)$ is the set of customers $z$ for which some path from $(\Vertex,\Position)$ to $(\CustCount+1,\CustCount+1)$ visits $z$ and has only $z$-marked arcs before. Then $z$ is needed in $(\Vertex\Wertex,\Position)$ if and only if the arc belongs to $\Network$, is $z$-marked, and $z\in\Chain^+(\Vertex,\Position)\cap\Chain^-(\Wertex,\Position+1)$. The sets $\Chain^+$ are computed by a breadth-first search from $(0,0)$ over the arcs of $\Network$, by increasing position, using
\begin{displaymath}
 \Chain^+(\Wertex,\Position+1)=\Big(\{\Wertex\}\text{ if the search reaches $(\Wertex,\Position+1)$}\Big)\cup\bigcup\big(\Chain^+(\Vertex,\Position)\cap\Memory(\Vertex\Wertex,\Position)\big),
\end{displaymath}
where the union is over the arcs $(\Vertex\Wertex,\Position)$ of $\Network$, and the sets $\Chain^-$ symmetrically, by decreasing position.

\section{Extended experimental results}\label{app:asymmetric}

Table~\ref{tab:bulhoes-rest} completes Table~\ref{tab:bulhoes} with the remaining instances considered by \citet{Bulhoes2018}. These instances are less demanding, and both algorithms solve them in a few minutes at most. The speedup is moderate in either direction, which is within what differences in the implementations and configurations can explain.

\begin{table}[t]
\centering
\small
\setlength{\tabcolsep}{2.5pt}
\caption{Remaining instances of \citet{Bulhoes2018}.}\label{tab:bulhoes-rest}
\begin{tabular}{@{}lr rrrrr rrrrr r@{}}
\toprule
 & & \multicolumn{5}{c}{Bulh\~oes et al.} & \multicolumn{5}{c}{Proposed} & \\
\cmidrule(lr){3-7}\cmidrule(lr){8-12}
Instance & Opt & $\ExpGap_0$ & $\ExpGap_\ExpRoot$ & $\ExpTime_\ExpRoot$ & $\ExpNodes$ & $\ExpTime_\ExpTotal$ & $\ExpGap_0$ & $\ExpGap_\ExpRoot$ & $\ExpTime_\ExpRoot$ & $\ExpNodes$ & $\ExpTime_\ExpTotal$ & $\ExpSpeed$\\
\midrule
dantzig42 & 12\,528 & 0.00 & 0.00 & 2 & 1 & 2 & 1.23 & 0.00 & 1 & 1 & 1 & 2.1\\
swiss42 & 22\,327 & 0.00 & 0.00 & 1 & 1 & 1 & 0.41 & 0.00 & 1 & 1 & 1 & 1.1\\
att48 & 209\,320 & 0.00 & 0.00 & 3 & 1 & 3 & 1.19 & 0.00 & 1 & 1 & 1 & 2.7\\
gr48 & 102\,378 & 0.00 & 0.00 & 2 & 1 & 2 & 1.85 & 0.00 & 1 & 1 & 1 & 2.1\\
hk48 & 247\,926 & 0.00 & 0.00 & 3 & 1 & 3 & 1.73 & 0.00 & 1 & 1 & 1 & 2.8\\
eil51 & 10\,178 & 0.00 & 0.00 & 2 & 1 & 2 & 1.61 & 0.00 & 2 & 1 & 2 & 1.4\\
berlin52 & 143\,721 & 0.00 & 0.00 & 3 & 1 & 3 & 2.41 & 0.00 & 1 & 1 & 1 & 2.5\\
brazil58 & 512\,361 & 0.00 & 0.00 & 6 & 1 & 6 & 3.88 & 0.00 & 4 & 1 & 4 & 1.4\\
st70 & 20\,557 & 0.00 & 0.00 & 8 & 1 & 8 & 2.17 & 0.00 & 7 & 1 & 7 & 1.1\\
eil76 & 17\,976 & 0.00 & 0.00 & 9 & 1 & 9 & 1.39 & 0.00 & 7 & 1 & 7 & 1.3\\
pr76 & 3\,455\,242 & 2.30 & 0.00 & 55 & 1 & 55 & 3.29 & 0.00 & 34 & 1 & 34 & 1.6\\
gr96 & 2\,097\,170 & 1.71 & 0.00 & 70 & 1 & 70 & 2.90 & 0.00 & 52 & 1 & 52 & 1.3\\
kroA100 & 983\,128 & 1.47 & 0.00 & 109 & 1 & 109 & 2.45 & 0.00 & 48 & 1 & 48 & 2.3\\
kroB100 & 986\,008 & 0.00 & 0.00 & 24 & 1 & 24 & 1.35 & 0.00 & 47 & 1 & 47 & 0.5\\
kroC100 & 961\,324 & 2.29 & 0.00 & 264 & 1 & 264 & 4.04 & 0.00 & 84 & 1 & 84 & 3.1\\
kroD100 & 976\,965 & 2.00 & 0.00 & 94 & 1 & 94 & 4.15 & 0.00 & 102 & 1 & 102 & 0.9\\
kroE100 & 971\,266 & 0.00 & 0.00 & 28 & 1 & 28 & 2.34 & 0.00 & 48 & 1 & 48 & 0.6\\
rd100 & 340\,047 & 0.83 & 0.00 & 69 & 1 & 69 & 1.68 & 0.00 & 44 & 1 & 44 & 1.6\\
lin105 & 603\,910 & 0.00 & 0.00 & 28 & 1 & 28 & 1.74 & 0.00 & 30 & 1 & 30 & 0.9\\
pr107 & 2\,026\,626 & 0.96 & 0.00 & 152 & 1 & 152 & 1.98 & 0.00 & 48 & 1 & 48 & 3.2\\
bier127 & 4\,545\,005 & 0.69 & 0.00 & 100 & 1 & 100 & 1.96 & 0.00 & 130 & 1 & 130 & 0.8\\
ch150 & 444\,424 & 1.34 & 0.00 & 564 & 1 & 564 & 2.48 & 0.00 & 373 & 1 & 373 & 1.5\\
\bottomrule
\end{tabular}

\end{table}

The experiments of Section~\ref{sec:experiments} start from an upper bound one unit above the cost of the best known solution, which is optimal in all of them (for d198, kroA200, kroB200, gr202, and pr226, we prove it in Table~\ref{tab:bulhoes}). In this appendix we consider instances for which the initial upper bound is not necessarily optimal: the asymmetric instances of TSPLIB, for which we take the cost of the tour found by the LKH-3 heuristic of \citet{Helsgaun2017} plus one, and kroA150, kroB150, and rat195, for which we replicate the experiment of \citet{Bulhoes2018} with their initial upper bound, which is larger than the optimum. Our algorithm benefits from a tighter upper bound mainly in variable fixing and in the exact search. The aim of the experiment is to test the robustness of the algorithm when it is not known in advance whether the initial upper bound is optimal. To deal with this uncertainty, we run a simple primal heuristic that improves $\UpperBound$ as early as possible, taking advantage of the generated columns. Table~\ref{tab:unknown} reports the results. In addition to the measures of Table~\ref{tab:bulhoes} for our algorithm, it shows the initial upper bound $\ExpUB$ and the time $\ExpTime_\ExpPH$ spent on the primal heuristic. In the instances in which the initial upper bound is optimal, this last column is the price of not knowing it in advance, since without the heuristic we would obtain the results of the main experiments (Section~\ref{sec:experiments}) for these instances. In the three symmetric instances, the heuristic costs much less than what is saved by knowing the optimum from the start (see Table~\ref{tab:bulhoes}), and our algorithm remains considerably faster than that of \citet{Bulhoes2018}.

\begin{table}[t]
\centering
\small
\setlength{\tabcolsep}{4pt}
\caption{Results on the asymmetric instances of TSPLIB (top) and on the symmetric instances whose initial upper bound is larger than the optimum (bottom).}\label{tab:unknown}
\begin{tabular}{lrrrrrrrr}
\toprule
Instance & Opt & $\ExpUB$ & $\ExpGap_0$ & $\ExpGap_\ExpRoot$ & $\ExpTime_\ExpRoot$ & $\ExpNodes$ & $\ExpTime_\ExpTotal$ & $\ExpTime_\ExpPH$\\
\midrule
br17 & 270 & 270 & 1.38 & 0.00 & 0 & 1 & 0 & 0\\
ftv33 & 19\,387 & 19\,387 & 2.50 & 0.00 & 0 & 1 & 0 & 0\\
ftv35 & 22\,811 & 22\,811 & 3.03 & 0.00 & 0 & 1 & 0 & 0\\
ftv38 & 25\,421 & 25\,421 & 2.29 & 0.00 & 1 & 1 & 1 & 0\\
p43 & 11\,452 & 11\,452 & 0.73 & 0.00 & 2 & 1 & 2 & 0\\
ftv44 & 32\,039 & 32\,039 & 4.54 & 0.00 & 2 & 1 & 2 & 0\\
ftv47 & 35\,984 & 35\,984 & 2.48 & 0.00 & 1 & 1 & 1 & 0\\
ry48p & 299\,144 & 299\,144 & 1.50 & 0.00 & 1 & 1 & 1 & 0\\
ft53 & 152\,818 & 152\,818 & 0.98 & 0.00 & 2 & 1 & 2 & 0\\
ftv55 & 37\,500 & 37\,500 & 1.87 & 0.00 & 2 & 1 & 2 & 0\\
ftv64 & 49\,860 & 49\,860 & 2.67 & 0.00 & 5 & 1 & 5 & 0\\
ft70 & 1\,268\,609 & 1\,268\,609 & 1.20 & 0.00 & 7 & 1 & 7 & 0\\
ftv70 & 59\,183 & 59\,204 & 4.40 & 0.00 & 35 & 1 & 35 & 1\\
kro124p & 1\,741\,964 & 1\,741\,964 & 4.15 & 0.46 & 221 & 3 & 316 & 10\\
ftv170 & 209\,213 & 210\,762 & 4.70 & 2.19 & 624 & 23 & 12\,864 & 369\\
\midrule
kroA150 & 1\,825\,769 & 1\,831\,766 & 2.83 & 0.00 & 1\,122 & 1 & 1\,122 & 39\\
kroB150 & 1\,786\,546 & 1\,793\,204 & 5.04 & 0.00 & 1\,635 & 1 & 1\,635 & 56\\
rat195 & 218\,632 & 218\,674 & 1.90 & 0.23 & 1\,959 & 3 & 3\,080 & 85\\
\bottomrule
\end{tabular}

\end{table}

Given a tour $\Path\in\TourUniverse$ added to the restricted $\Master$, which need not be elementary, the primal heuristic first removes repeated visits, keeping only the first occurrence of each customer, and reinserts the missing customers one by one, in random order, at the position that increases the cost the least. It then applies destroy-and-repair: it iteratively removes a segment of consecutive customers, whose size is between $5\%$ and $10\%$ of the customers, and reinserts them in the same way, keeping the result if its cost decreases, until $\VertexCount/4$ iterations without improvement, where $\VertexCount=\CustCount+2$ is the number of vertices of the network. Finally, a local search with swap, 2-opt, and shift moves is applied, and the cheaper of the two resulting tours is kept. The heuristic is not applied to all the tours added to the restricted $\Master$, but to those of smallest cost, at the end of the relax-ng stage and at the end of each sequence of exact and sparsified pricing problems, with a maximum effort. The effort is proportional to the number of labels enumerated by the pricing problems: the work, measured as the number of vertices visited while evaluating tours, is limited to $\HeurElem$ times that number for making the tours elementary, and to $\HeurWork$ times for improving them. Table~\ref{tab:parameters} lists the values of both factors for each stage.

\section{Parameter values}\label{app:parameters}

Table~\ref{tab:parameters} lists the values of the parameters, which are the same for all the instances and nodes of the tree; the values of $\Slack$ and $\AugMin_s$ are only the initial ones, as they are inherited by the children. Values for the stage of the column generation with the relax-ng labeling and for the exact stage are separated by a vertical bar. Values that depend on the instance are given in terms of $\VertexCount$, the number of vertices. The values were selected as reasonable according to the results on the instances rat99, eil101, and pr144, which branch little, and on gr120, which branches more.
\begin{table}[tbh]
\centering\small
\caption{Values of the parameters.}\label{tab:parameters}
\begin{tabular}{@{}llll@{}}
\toprule
Parameter & Value & Parameter & Value\\
\midrule
\multicolumn{4}{@{}l}{\emph{Overview (Section~\ref{sec:overview})}}\\
$\NGSize$ & $5$ & $\SoftCap$ & $2\VertexCount^{3.5}$\\
$\Rounds$ & $4$ & $\HardCap$ & $3\VertexCount^{3.5}$\\
$\Augmentations$ & $2$ & $\FewArcs$ & $3\VertexCount^{2.5}/5$\\
$\MinImprove$ & $10\%$ & & \\
\midrule
\multicolumn{4}{@{}l}{\emph{Exact search (Section~\ref{sec:labeling:exact})}}\\
$\ExactEffort$ & $1$ & $\PeakFactor$ & $0.9$\\
\midrule
\multicolumn{4}{@{}l}{\emph{Column generation (Section~\ref{sec:column generation})}}\\
$\CGGap^*$ & $2\%$ & $\CGGap$ & $15\%$\\
$\MaxCols$ & $\VertexCount/10$ | $2\VertexCount/5$ & $\EffortMin$ & $0.0075$\\
$\Slack$ (initial) & $0.05$ & $\EffortMax$ & $0.02$\\
$\SlackFactor$ & $1.1$ & $\SparseIters$ & $15$\\
Compaction limit & $7(\VertexCount+|\CutSet|)$ | $10(\VertexCount+|\CutSet|)$ & $\RaiseMax$ & $3$\\
Compaction fraction kept & $0.75$ | $0.5$ & $\WarmPenalty$ & $1$\\
Compaction age & $\VertexCount/4$ & & \\
\midrule
\multicolumn{4}{@{}l}{\emph{Ng-memory augmentation (Section~\ref{sec:memory augmentation})}}\\
$\AugStep$ & $0.05$ & $\CycleGoal$ & $\VertexCount^2/2$\\
$\CapStep$ & $1$ & & \\
\midrule
\multicolumn{4}{@{}l}{\emph{Cuts (Section~\ref{sec:separation} and Appendix~\ref{app:separation})}}\\
$\MaxCuts$ & $\VertexCount/2$ & $\TabuIter$ & $200$\\
$\MinViolation$ & $0.02$ & $\TabuPatience$ & $30$\\
$\MinLSEC$ & $\VertexCount/3$ & $\TabuSets$ & $\VertexCount^{1.5}$\\
$\PurgeAge$ & $2$ & $\SegLength$ & $\VertexCount^{0.5}$\\
$\TabuLength$ & $\VertexCount^{0.5}/2$ & $\SegStart$ & $0.25$\\
$\TabuStart$ & $2$ & & \\
\midrule
\multicolumn{4}{@{}l}{\emph{Branching (Section~\ref{sec:branching})}}\\
$\SpreadCands$ & $25$ & $\ProbePenalty$ & $2$\\
$\ProbeCands$ & $5$ & $\CGPenalty$ & $0.5$\\
\midrule
\multicolumn{4}{@{}l}{\emph{Primal heuristic (Appendix~\ref{app:asymmetric})}}\\
$\HeurWork$ & $0.5$ | $2$ & $\HeurElem$ & $0.125$ | $0.25$\\
\bottomrule
\end{tabular}
\par\smallskip
{\footnotesize $\CGGap^*$ is the value for the first column generation of the root node.}

\end{table}

\end{document}